\documentclass[reprint,aps,prd,amsmath,amssymb,floatfix,nofootinbib,superscriptaddress,longbibliography]{revtex4-2}
\usepackage{graphicx}
\usepackage{booktabs}
\usepackage{mathtools}
\usepackage{mathrsfs}
\usepackage[colorlinks=true,linkcolor=blue,citecolor=blue,urlcolor=blue]{hyperref}

\makeatletter
\AtBeginDocument{%
\long\def\@makecaption#1#2{%
  \par
  \vskip\abovecaptionskip
  \begingroup
    \small\rmfamily
    \samepage
    \flushing
    \let\footnote\@footnotemark@gobble
    \@make@capt@title{#1}{#2}\par
  \endgroup
  \vskip\belowcaptionskip
}}
\makeatother

\newcommand{\dd}{\mathrm{d}}

\begin{document}

\title{Hyperboloidal method for kink collisions in two-dimensional dilaton gravity}
\author{Zhen-Tao He}
\affiliation{School of Physical Sciences, University of Chinese Academy of Sciences, Beijing 100049, China}

\author{Yuan Zhong}
\affiliation{MOE Key Laboratory for Nonequilibrium Synthesis and Modulation of Condensed Matter, School of Physics, Xi'an Jiaotong University, Xi'an 710049, China}
\email{zhongy@mail.xjtu.edu.cn}
\thanks{Corresponding author}

\author{An{\i}l Zengino\u{g}lu}
\affiliation{Institute for Physical Science and Technology, University of Maryland, College Park, MD 20742, USA}
\email{anil@umd.edu}
\thanks{Corresponding author}

\date{\today}

\begin{abstract}
Studying radiative degrees of freedom in kink collisions is essential for understanding kink interactions, especially when internal modes can radiate, yet a fully developed framework has been lacking.
We present a scri-fixing hyperboloidal approach for nonlinear kink collisions in two-dimensional dilaton gravity, using hyperboloidal slices that extend to the asymptotic anti-de Sitter ($\mathrm{AdS}_2$) Poincar\'e horizons to extract outgoing radiation and quantify the radiated energy.
The energy spectra exhibit resonant peaks near the longest-lived quasi-bound-state frequency.
{The 1-bounce and 2-bounce spectra also show peaks near its second harmonic, and bions exhibit additional peaks sensitive to the initial velocity.}
Furthermore, the hyperboloidal framework enables efficient and accurate evolutions to probe late-time spacetime geometry.
The Ricci scalar remains finite in all simulations considered, but the central conformal factor $\mathrm{e}^{A}$ decays as $t^{-2}$, suggesting that the conformally flat chart spans a finite interval of proper time along the central worldline.
For the escaping collisions studied here, the matter field relaxes to the Minkowski vacuum and the late-time metric is well approximated by a flat wedge.
For bions, the matter field is nearly uniform across the bulk on late slices.
This work presents the first study of asymptotic radiation at null boundaries in kink collisions and applies scri-fixing hyperboloidal compactification to the nonlinear dilaton-gravity field equations.
\end{abstract}

\maketitle

\section{Introduction} 

Topological defects are widely present in many fields of modern physics, ranging from condensed matter physics to cosmology~\cite{Vachaspati2007,Campo2014}.
Their interactions have been studied for decades.
For kink-antikink (K$\bar{\rm K}$) collisions, a central role is played by the internal degrees of freedom (DoF) of the system, such as normal modes \cite{Sugiyama1979,Campbell:1983xu}, delocalized modes \cite{Dorey2011,Adam2022,Santos2025}, and quasi-normal modes (QNMs) or quasi-bound states (QBSs) \cite{Dorey2018,Campos2020,He:2026mvn}.
The internal DoF, which mediate energy exchange in K$\bar{\rm K}$ collisions, are responsible for the well-known fractal structure of resonance windows \cite{Moshir1981,Campbell:1983xu,Anninos1991,Goodman2007}.
The collective-coordinate method (CCM) based on these internal DoF {can provide} a quantitative understanding of this intricate resonant-energy-exchange mechanism \cite{Sugiyama1979,Manton2021,Adam2022,Adam2023}.

A deeper understanding of {K$\bar{\rm K}$ collisions} also requires accounting for radiative DoF, which provide a channel for energy dissipation.
A large body of work has investigated kink--radiation interactions \cite{Manton:1996ex,Romanczukiewicz:2003tn,Romanczukiewicz:2005jm,Forgacs:2008az,NavarroObregon2023}, as well as {soliton--meson interactions in the quantum regime} \cite{Kawarabayashi:1988xz,Uehara:1989bi,Hayashi:1990nj,Uehara:1991jf,Hayashi:1992ib,Evslin:2022xdz,Evslin:2022xvs,Evslin:2022wyx,Evslin:2022fzf,Evslin:2023ypw,Evslin:2023oub,Evslin:2023egm,Liu:2023gjv,Evslin:2024czr,Guo:2026mcc,Bayarsaikhan:2026iak}.
However, quantifying radiation emitted from K$\bar{\rm K}$ collisions remains difficult.
In numerical studies, one typically truncates the computational domain by introducing artificial timelike outer boundaries and imposes periodic or reflecting boundary conditions; the simulation must then be stopped before returning radiation contaminates the region of interest (see, e.g., Refs.~\cite{Dorey:2021mdh,Zhong:2019fub}).
Although damping terms \cite{Bazeia2023} or a Mur boundary condition \cite{Alonso-Izquierdo:2021tqz} can reduce returning radiation, {far-field extraction requires care to distinguish physical radiation from artifacts of the outer-boundary treatment}.
In addition, within the CCM framework, the inclusion of radiative DoF is still not fully developed \cite{Adam2022,Adam2023,NavarroObregon2023}.

For self-gravitating kinks, the asymptotic mass threshold can vanish for {one or both of the vacua connected by the kink}, extending the radiation continuum down to zero frequency \cite{He:2026mvn,Chattopadhyay:2026hqe}.
{Moreover}, internal resonances can be quasi-normal or quasi-bound and leak into the open asymptotic channel.
In this case, radiation effects are too significant to be neglected.
When backreaction is taken into account, spurious reflections caused by inappropriate boundary conditions can contaminate relevant features of the solution, and constructing nonreflecting or absorbing boundary conditions is rather difficult. 
For the approximate asymptotic boundary conditions typically used in this scenario \cite{Takamizu:2006gm,Takamizu:2007ks}, it was found that the resulting constraint violations are much larger than the initial violation and propagate into the computational domain approximately along null characteristics \cite{He:2026mvn}.
Such a treatment can capture the central collision before boundary contamination arrives, but extracting far-field radiation requires a large domain and correspondingly greater computational cost.

Radiation from isolated gravitating systems is naturally studied at future null infinity \cite{Penrose:1962ij}. Including this asymptotic boundary in the evolution domain is an attractive idea to resolve the aforementioned difficulties. In this paper, we use spacelike slices that approach cuts of null infinity combined with conformal compactification that places null infinity (scri) at a fixed, finite coordinate location. This idea is known as hyperboloidal scri-fixing \cite{Zenginoglu:2007jw}. This method has been applied to study sine-Gordon kink internal modes in wormholes~\cite{Bizon2021Wormhole}.
But such studies are confined to a fixed background due to the complications related to the Einstein equations where conformal compactification leads to formally singular terms. 
Friedrich's conformal field equations resolve this difficulty by an extended, regular formulation of the hyperboloidal initial value problem for the Einstein equations \cite{friedrich1983cauchy}. Early numerical implementations demonstrated evolution and radiation extraction on compactified domains, including spherical scalar-field collapse \cite{Hubner:1994pd,Frauendiener:1997ze,Hubner:1999th}. This work exposed difficulties with constraint preservation, gauge evolution, and the motion of the conformal boundary across the grid \cite{Husa:2002kk}. 

Scri-fixing keeps null infinity at a time-independent coordinate location through a suitable choice of hyperboloidal foliation and compactification \cite{Zenginoglu:2007jw, Zenginoglu:2008pw}. It has enabled accurate long-time evolutions and waveform extraction in black-hole perturbation theory~\cite{Zenginoglu:2008uc,Bernuzzi:2011aj,Zenginoglu:2011zz,Bernuzzi2025Extraction}. However, the extension of this idea to free evolution of the nonlinear Einstein equations turned out to be difficult. Free, stable hyperboloidal evolution was demonstrated in spherical symmetry by solving the Einstein equations coupled to a scalar field with conformally compactified generalized Baumgarte--Shapiro--Shibata--Nakamura (BSSN) and Z4 formulations  \cite{Vano-Vinuales:2014koa,Vano-Vinuales:2014ada,Vano-Vinuales:2015lhj,Vano-Vinuales:2016mbo}. This framework has been extended to the Einstein--Maxwell--Klein--Gordon system and nonlinear charged-scalar radiation extraction, with initial data for neutron stars and black holes \cite{Alvares:2025jjm,Alvares:2025pbi,Vano-Vinuales:2025oai}. A complementary free-evolution approach uses dual foliation with generalized harmonic gauge \cite{Hilditch:2015qea,Hilditch:2016xzh,Duarte:2022vxn}.
Its spherical implementation demonstrated scalar collapse, black-hole perturbations, and direct extraction of ringdown and tails at null infinity~\cite{Peterson:2024bxk, Peterson:2025csg}.
Three-dimensional free hyperboloidal evolutions have used BSSN/Z4 formulations for perturbations of Minkowski spacetime~\cite{VanoVinuales2026Free3D} and for a nearly head-on binary black hole merger~\cite{ZhuOstor2026Binary}. A complementary approach has demonstrated Cauchy--hyperboloidal waveform extraction for a binary merger and two-way matching for a perturbed Schwarzschild black hole~\cite{Zenginoglu2026Matching}.

Spherical vacuum gravity has no local radiative degrees of freedom. Therefore, many of the spherical tests listed above use matter fields to demonstrate nontrivial dynamics. 
In intrinsic two-dimensional Einstein gravity, the identity $\mathcal{R}_{ab}=\tfrac12 g_{ab}\mathcal{R}$ makes the ordinary Einstein tensor vanish identically, so the Einstein--Hilbert term alone supplies no local metric equations \cite{Grumiller:2002nm}.
Mann--Morsink--Sikkema--Steele (MMSS) gravity avoids this degeneracy through the dilaton coupling to curvature \cite{Mann:1991md}.
The trace of its metric equation gives $\Box\varphi=-\kappa V(\phi)$, where $\varphi$ is the dilaton, $\kappa$ is the gravitational coupling, and $V(\phi)$ is the scalar potential; together with the dilaton equation $\mathcal{R}+\Box\varphi=0$, this implies $\mathcal{R}=\kappa V(\phi)$.
The vacuum regions therefore have constant curvature, but an evolving scalar field exploring the nonconstant potential changes the curvature during a K$\bar{\rm K}$ collision.

Here we solve the fully nonlinear hyperboloidal evolution problem for a self-gravitating scalar field in $(1+1)$-dimensional MMSS dilaton gravity~\cite{Mann:1991md}.
{In this model the compactified null boundaries are future $\mathrm{AdS}_2$ Poincar\'e horizons rather than conformal null infinity.}
Each is a one-way future null outflow boundary, so the scri-fixing construction applies to it directly.
The metric and matter fields evolve together during K$\bar{\rm K}$ collisions, with the outgoing radiation extracted at the future Poincar\'e horizons of the asymptotic $\mathrm{AdS}_{2}$ regions. We apply the hyperboloidal layer approach, using standard coordinates in an interior domain coupled to a hyperboloidal exterior across a matching interface \cite{Zenginoglu:2010cq}. Inside the layer, to solve the hyperboloidal dilaton-gravity field equations we subtract the asymptotic $\mathrm{AdS}_2$ vacuum, which  regularizes the logarithm of the metric's conformal factor and the conformal source terms at the compactified boundary. We validate the construction with linear resonance calculations and an energy--flux balance, monitor the constraints in nonlinear collisions, and derive and test a nonlinear energy--flux balance law at the horizons.
The resulting waveforms provide numerical evidence of quasi-bound-state leakage in the collision dynamics.
Moreover, this approach enables accurate long-time evolutions to probe the late-time spacetime geometry after the collision.
This gives a nonlinear example in which asymptotic regularity, constraint preservation, and radiation extraction can be studied within the hyperboloidal framework.

The rest of this paper is organized as follows.
In Sec.~\ref{sec:model}, we review the self-gravitating $\phi^4$ kink and recast its field equations in a conformally flat gauge.
In Sec.~\ref{sec:methods}, we construct the hyperboloidal layers that penetrate the Poincar\'e horizons, through which the outgoing radiation leaves the computational domain.
In Sec.~\ref{sec:linear}, we evolve linear perturbations on the kink background to extract the quasi-bound states and validate the method with an exact energy--flux balance.
In Sec.~\ref{sec:nonlinear}, we evolve fully nonlinear K$\bar{\rm K}$ collisions, monitor the constraint violations, establish a nonlinear energy--flux balance, analyze the energy spectral density, and investigate the late-time spacetime geometry.
Finally, we present our conclusions in Sec.~\ref{sec:conclusion}.
Details of the frequency-domain exterior complex scaling calculation and an alternative derivation of the nonlinear energy--flux balance from the outgoing null constraint are provided in Appendices~\ref{app:ecs} and~\ref{app:null-constraint-flux}, respectively.
{Throughout this paper, we use units with $c=1$.}

\section{The model} \label{sec:model}

To prepare for the hyperboloidal-layer construction in Sec.~\ref{sec:methods}, we set up the static kink background (Sec.~\ref{sec:kink}) and the conformally flat evolution system (Sec.~\ref{sec:conformal}), focusing on the asymptotic boundary structure and the principal part of the field equations.

\subsection{Self-gravitating kink} \label{sec:kink}

We study the MMSS dilaton-gravity action in two spacetime dimensions~\cite{Mann:1991md},
\begin{equation}
\mathcal{S}=\frac{1}{\kappa}\int\dd^{2}x\,\sqrt{-g}\Big[
\varphi \mathcal{R}-\frac{1}{2}(\nabla \varphi)^{2}+\kappa\mathcal{L}_{m}\Big],
\end{equation}
with a positive gravitational coupling constant $\kappa$, a dilaton field $\varphi$, the Ricci scalar $\mathcal{R}$, and the matter Lagrangian density
\begin{equation}
\mathcal{L}_{m}=-\frac{1}{2}(\nabla\phi)^{2}-V(\phi),
\end{equation}
where $\phi$ is a self-interacting scalar field, and $V(\phi)$ is a biased double-well potential~\cite{Zhong:2021gxs}
\begin{equation}
V(\phi)=\frac{(\phi^{2}-1)^{2}}{2d^{2}}
-\frac{\kappa}{8d^{2}}\left(\phi-\frac{1}{3}\phi^{3}-\frac{2}{3}\right)^{2}.
\label{eq:Vpot}
\end{equation}
Note that $\kappa$, $\varphi$, and $\phi$ are dimensionless, and $d$ is the width of the kink introduced below.
{We use the kink width as our unit of length ($d=1$), retaining factors of $d$ where useful to display dimensions.}

Variation with respect to the metric $g_{ab}$ yields the gravitational field equations~\cite{Zhong:2021gxs}
\begin{equation}
\mathcal{G}_{ab}=\kappa\mathcal{T}_{ab},
\label{eq:metric}
\end{equation}
with
\begin{align}
\mathcal{G}_{ab}&=2g_{ab}\Box\varphi-2\nabla_{a}\nabla_{b}\varphi
-\nabla_{a}\varphi\nabla_{b}\varphi
+\frac{1}{2}g_{ab}(\nabla\varphi)^{2},
\\
\mathcal{T}_{ab}&=\nabla_{a}\phi\nabla_{b}\phi
-\frac{1}{2}g_{ab}(\nabla\phi)^{2}
-g_{ab}V.
\end{align}
Variation with respect to the dilaton and the matter field gives
\begin{align}
\mathcal{R}+\Box\varphi&=0,
\label{eq:dilaton}\\
\Box\phi-V_{,\phi}(\phi)&=0,
\end{align}
respectively.
The trace of Eq.~\eqref{eq:metric} gives $\Box\varphi=-\kappa V$, which, combined with Eq.~\eqref{eq:dilaton}, implies $\mathcal{R}=\kappa V$.

For the non-factorizable metric ansatz~\cite{Stoetzel:1995gb,Randall:1999vf,Randall:1999ee}
\begin{equation}
\dd s^{2}=-\mathrm{e}^{2A(\xi)}\,\dd t^{2}+\dd\xi^{2},
\label{eq:xi}
\end{equation}
the potential~\eqref{eq:Vpot} supports an exact $\phi^{4}$ kink (K)~\cite{Zhong:2021gxs}
\begin{align}
\phi_{\mathrm{K}}(\xi)&=\tanh\frac{\xi}{d},
\label{eq:kink-phi}
\end{align}
interpolating between two distinct vacua: as $\xi\to +\infty$, the kink approaches the minimum $V(+1)=0$ with $\phi_{\rm K}\to +1$, yielding a Minkowski geometry. As $\xi\to -\infty$, the kink approaches the second minimum with $\phi_{\rm K}\to -1$, where the negative vacuum energy $V_{-}=V(-1)=-2\kappa/(9d^{2})$ acts as an effective negative cosmological constant, supporting an $\mathrm{AdS}_{2}$ geometry of constant curvature $\mathcal{R}=\kappa V_{-}<0$.
The warp factor associated with the kink reads
\begin{align}
A_{\mathrm{K}}(\xi)&=-\frac{\kappa}{6}\biggl[\ln\cosh\frac{\xi}{d}
+\frac{1}{4}\tanh^{2}\frac{\xi}{d}-\frac{\xi}{d}\biggr],
\label{eq:kink}
\end{align}
with the asymptotic behavior
\begin{equation}
A_{\mathrm{K}}(\xi)\sim
\begin{cases}
k\xi+A_{\mathrm{M}}, & \xi\to-\infty,
\\[2pt]
A_{\mathrm{M}}, & \xi\to+\infty,
\end{cases}
\end{equation}
where $k=\kappa/(3d)$ and 
\begin{equation}
A_{\mathrm{M}}=\frac{\kappa}{6}\Bigl(\ln 2-\frac{1}{4}\Bigr)>0.
\end{equation}
Together with the dilaton profile $\varphi=2A_{\mathrm{K}}$, $(\phi_{\mathrm{K}},A_{\mathrm{K}})$ forms an exact static solution of the field equations.
In addition, an antikink ($\bar{\mathrm{K}}$) is given by the spatial reflection of the kink solution~\eqref{eq:kink-phi} and~\eqref{eq:kink}, namely $\phi_{\bar{\mathrm{K}}}(\xi)=\phi_{\mathrm{K}}(-\xi)$ and $A_{\bar{\mathrm{K}}}(\xi)=A_{\mathrm{K}}(-\xi)$.

\subsection{Field equations in conformally flat gauge} \label{sec:conformal}

Both linear perturbations of the static kink background and nonlinear collisions of a K$\bar{\mathrm{K}}$ pair can be evolved in a conformally flat gauge~\cite{Zhong:2021gxs,He:2026mvn}, where the evolution equations have the flat one-dimensional wave operator as their principal part.

For the linear perturbation, the coordinate $\xi$ is replaced by a conformal coordinate
\begin{equation}
z(\xi)=\int_{0}^{\xi}\mathrm{e}^{-A_{\mathrm{K}}(\bar\xi)}\,\dd\bar\xi,
\label{eq:Zdef}
\end{equation}
under which the warp factor diverges logarithmically as $A_{\mathrm{K}}\sim-\ln(k|z|)$ for $z\to-\infty$.
Thus, the metric
\begin{equation}
\begin{aligned}
\dd s^{2}&=\mathrm{e}^{2A_{\mathrm{K}}}(-\dd t^{2}+\dd z^{2}) 
\\
&\sim 
\frac{1}{k^2z^2} \left(-\dd t^{2}+\dd z^{2}\right),\quad z\to-\infty
\end{aligned}
\end{equation}
gives the Poincar\'e form of AdS$_2$, and the asymptotic boundary $z\to-\infty$ is {the $\mathrm{AdS}_2$ Poincar\'e horizon $\mathcal{H}_{\mathrm{P}}$.}

Linear scalar perturbations on the static background then obey the wave equation~\cite{Zhong:2021gxs}
\begin{equation}
\psi_{tt}-\psi_{zz}+V_{\mathrm{eff}}(z)\psi=0,
\label{eq:linmaster}
\end{equation}
with the effective potential
\begin{equation}
V_{\mathrm{eff}}(z)=\frac{\partial_z^2f(z)}{f(z)},
\qquad
f(z)=\frac{\partial_z\phi_{\rm K}(\xi(z))}{2\partial_zA_{\rm K}(\xi(z))}.
\end{equation}
{On the $\mathrm{AdS}_2$ side} ($z\to-\infty$),
\begin{equation}
V_{\mathrm{eff}}=\frac{\alpha_{\kappa}}{z^{2}}+o(z^{-2})\quad \text{with}\;
\alpha_{\kappa}=\frac{36}{\kappa^{2}}+\frac{6}{\kappa},
\label{eq:Valpha}
\end{equation}
while {on the Minkowski side} ($z\to+\infty$),
\begin{equation}
V_{\mathrm{eff}}\to\mu^{2}=\frac{4\mathrm{e}^{2A_{\mathrm{M}}}}{d^{2}}.
\label{eq:mu2}
\end{equation}
Therefore, the perturbation $\psi$ is massless {on the $\mathrm{AdS}_2$ side}, but possesses an effective mass $\mu$ {at the Minkowski end}.

For the nonlinear K$\bar{\mathrm{K}}$ collision, we use the metric ansatz 
\begin{equation}
\dd s^{2}=\mathrm{e}^{2A(t,z)}(-\dd t^{2}+\dd z^{2}).
\label{eq:conformal}
\end{equation}
With the dilaton choice $\varphi=2A$, {the dilaton equation~\eqref{eq:dilaton} reduces in this gauge to $(\partial_{t}^{2}-\partial_{z}^{2})(\varphi-2A)=0$, so the choice is preserved once $\varphi-2A$ and $\partial_{t}(\varphi-2A)$ vanish on the initial slice.}
The nonlinear system is given by \cite{He:2026mvn}
\begin{align}
A_{tt}-A_{zz}&=\frac{\kappa}{2}\,\mathrm{e}^{2A}V(\phi),
\label{eq:Atteq}\\
\phi_{tt}-\phi_{zz}&=-\mathrm{e}^{2A}V_{,\phi}(\phi),
\label{eq:phitteq}
\end{align}
together with the momentum and Hamiltonian constraints
\begin{align}
\mathscr{M}&\coloneqq\mathcal{G}_{tz}-\kappa\mathcal{T}_{tz}
=4(A_{z}A_{t}-A_{tz})-\kappa\phi_{z}\phi_{t},
\label{eq:M}\\
\mathscr{H}&\coloneqq
\mathcal{G}_{tt}-\kappa\mathcal{T}_{tt}
\nonumber\\
&=2\bigl(A_{t}^{2}+A_{z}^{2}-2A_{zz}\bigr)
-\frac{\kappa}{2}\Bigl(2\mathrm{e}^{2A}V+\phi_{z}^{2}+\phi_{t}^{2}\Bigr).
\label{eq:H}
\end{align}
Note that the principal parts of the nonlinear Eqs.~\eqref{eq:Atteq} and~\eqref{eq:phitteq} are still governed by the flat one-dimensional wave operator.
For the K$\bar{\mathrm{K}}$ collisions considered below, both ends $z\to\pm\infty$ remain Poincar\'e horizons $\mathcal{H}_{\rm P}$ of the asymptotic $\mathrm{AdS}_{2}$ vacuum.
To remove the logarithmic divergence of $A$ at these horizons, we evolve regular vacuum-subtracted fields, as will be described in Sec.~\ref{sec:compact}.

\section{Hyperboloidal method for kink dynamics}
\label{sec:methods}

We compactify the asymptotic ends in Sec.~\ref{sec:compact} and introduce a characteristic-preserving hyperboloidal time in Sec.~\ref{sec:tau}. 
The Poincar\'e horizons and Minkowski spatial infinity are placed on the fixed computational grid without artificial finite outer boundaries.
In Sec.~\ref{sec:char}, we reduce the wave equation to a first-order characteristic form for subsequent numerical implementation.

\subsection{Spatial compactification in an outward coordinate} 
\label{sec:compact}

The construction follows the hyperboloidal-layer method of Ref.~\cite{Zenginoglu:2010cq} and is most transparent on one asymptotic side.
Let $x\ge0$ denote an outward coordinate increasing toward an asymptotic boundary, namely a Poincar\'e horizon of the AdS$_{2}$ end or {spatial infinity $i^0$ of the Minkowski end}.
Let $R$ denote the layer interface, $W$ the compact-layer width, $S=R+W$ the compactified boundary location, and $\rho(x)\in[0,S]$ the compactified outward spatial coordinate.

{We define the compactification by}
\begin{equation}
\rho(x) =
\begin{cases}
x,& 0\le x\le R,
\\[2pt]
R+W y(x),& R<x<\infty,
\end{cases}
\label{eq:compact}
\end{equation}
where $y(x)\in(0,1)$ is the unique solution of
\begin{equation}
{\frac{y(x)}{1-y(x)^m}=\frac{x-R}{W},}
\label{eq:compact-y}
\end{equation}
with an even integer $m\ge4$, whose numerical choice will be discussed in Sec.~\ref{sec:linear}.
The spatial Jacobian reads
\begin{equation}
G(\rho)\coloneqq\frac{\dd\rho}{\dd x}
=
\begin{cases}
1,& \rho\le R,
\\
\dfrac{(1-y^m)^{2}}{1+(m-1)y^{m}},& R<\rho\leq S,
\end{cases}
\label{eq:G}
\end{equation}
with $y=(\rho-R)/W$.
Note that $G$ is $(m-1)$-times continuously differentiable ($C^{m-1}$) across the interface $\rho=R$, and it vanishes quadratically in $(1-y^m)$ at the compactified end $\rho=S$.

We decompose the total spatial region $z\in(-\infty,+\infty)$ into three domains:
\begin{equation}
\mathcal D_{\rm tot}=\mathcal D_{\rm L}\cup\mathcal D_{\rm C}\cup\mathcal D_{\rm R},
\label{eq:domains}
\end{equation}
where $\mathcal D_{\rm C}$ denotes the central domain $z\in[-R,R]$, and $\mathcal D_{\rm L}:z<-R$ and $\mathcal D_{\rm R}:z>R$ are the two exterior domains.
Each exterior is compactified by the mapping~\eqref{eq:compact} via its own outward coordinate, i.e., $x=z$ on the right and $x=-z$ on the left.

\paragraph{{Asymmetric ends for linear perturbations.}}
{For the static kink, the left exterior $\mathcal D_{\rm L}$ approaches the AdS$_2$ Poincar\'e horizon and the right exterior $\mathcal D_{\rm R}$ approaches Minkowski spatial infinity $i^0$.
}

\paragraph{Symmetric ends for nonlinear collisions.}
{For the K$\bar{\mathrm K}$ collision, both exteriors in Eq.~\eqref{eq:domains} approach $\mathrm{AdS}_2$ Poincar\'e horizons.
}
In the central patch $\mathcal{D}_{\rm C}$, we evolve the physical fields $(A,\phi)$.
In the exterior patches $\mathcal{D}_{\rm L}$ and $\mathcal{D}_{\rm R}$, we evolve the vacuum-subtracted variables
\begin{equation}
a=A-A_{0},\qquad \chi=\phi+1,
\label{eq:sub}
\end{equation}
where $A_0$ is an exact boosted $\mathrm{AdS}_{2}$ vacuum reference
\begin{align}
A_{0}(t,x)&=-\ln\big[kD(t,x)\big],
\\
D(t,x)&=\alpha x+\beta t+C,
\quad
\alpha^{2}-\beta^{2}=1,
\label{eq:Ddef}
\end{align}
with $\alpha=\gamma$, $\beta=\gamma v$, and $\gamma=1/\sqrt{1-v^{2}}$ for an asymptotic boost velocity $v$.
Here, $C$ is an offset constant that will be fixed numerically when constructing the initial data (see Sec.~\ref{sec:scheme}).
Then, the subtracted evolution equations in the exterior are
\begin{align}
a_{tt}-a_{xx}&=\mathcal{S}_{a},
\\
\chi_{tt}-\chi_{xx}&=\mathcal{S}_{\chi},
\end{align}
with the nonlinear source terms
\begin{align}
\mathcal{S}_{a}&=\frac{\kappa}{2}\mathrm{e}^{2A_{0}}\Bigl[\mathrm{e}^{2a}V(-1+\chi)-V_{-}\Bigr],
\label{eq:nonlinSa}
\\[2pt]
\mathcal{S}_{\chi}&=-\mathrm{e}^{2(A_{0}+a)}V_{,\phi}(-1+\chi),
\label{eq:nonlinSchi}
\end{align}
where we use the fact that $A_{0}$ is an exact vacuum solution of the dilaton-gravity equations ($A_{0,tt}-A_{0,xx}=\kappa\mathrm{e}^{2A_{0}}V_{-}/2$).
Note that the source terms $\mathcal{S}_{a}$ and $\mathcal{S}_{\chi}$ decay as $\mathcal{O}(x^{-2})$ for bounded $a$ and $\chi$.

\subsection{Hyperboloidal time} \label{sec:tau}

\begin{figure}
\centering
{\includegraphics[width=\columnwidth]{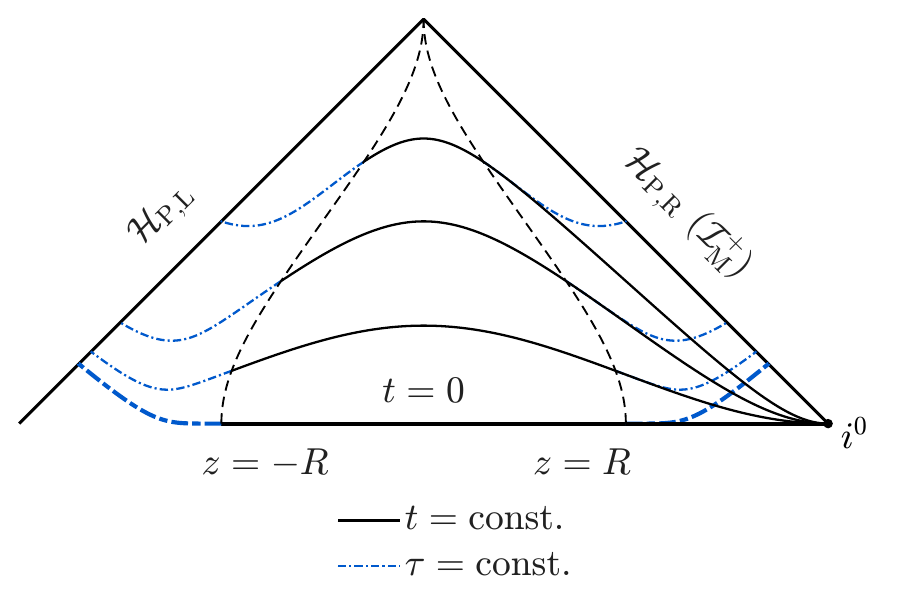}}
\caption{Penrose diagram illustrating foliations for the time evolution of linear perturbations and nonlinear collisions.
For linear perturbations, solid curves show $t=\mathrm{const.}$ in $\mathcal{D}_{\rm C}$ and in the right Minkowski region $\mathcal{D}_{\rm R}$, ending at $i^0$.
Dash-dotted curves show $\tau=\mathrm{const.}$ in both $\mathcal{D}_{\rm L}$ and $\mathcal{D}_{\rm R}$ for nonlinear collisions (and in $\mathcal{D}_{\rm L}$ for linear perturbations).
Thicker curves mark the initial slices; dashed curves mark the interfaces $z=\pm R$.
The future null edges $\mathcal{H}_{\rm P,L/R}$ are AdS$_2$ Poincar\'e horizons. 
For linear perturbations, the right edge is Minkowski future null infinity $\mathcal{I}_{\rm M}^{+}$.}
\label{fig:penrose}
\end{figure}

In the asymptotically AdS$_{2}$ exterior, we introduce the characteristic-preserving height function $h(x)=x-\rho(x)$
and define a hyperboloidal time $\tau=t-h(x)$, which preserves the outgoing retarded coordinate $u=t-x=\tau-\rho$.

In the central domain $\mathcal{D}_{\rm C}$, $\tau=t$ for both the linear and nonlinear problems. The same identification $\tau=t$ is kept in the asymptotically Minkowski domain $\mathcal{D}_{\rm R}$ for the linear perturbation problem.
The nonlinear collision uses constant-$\tau$ foliations in both exterior domains $\mathcal{D}_{\rm L}$ and $\mathcal{D}_{\rm R}$; the linear problem uses them only in $\mathcal{D}_{\rm L}$.
Both constant-$\tau$ and constant-$t$ foliations are shown in Fig.~\ref{fig:penrose}.

The corresponding coordinate derivative transformations are
\begin{equation}
\partial_{t}=\partial_{\tau},\qquad
\partial_{x}=-H\,\partial_{\tau}+G\,\partial_{\rho},
\label{eq:trans}
\end{equation}
where
\begin{equation}
{
H=\frac{\dd h(x)}{\dd x}=
\begin{cases}1-G,&\text{AdS$_2$ layer},
\\
0,&\text{center and Minkowski layer}.
\end{cases}
}
\label{eq:height}
\end{equation}

{Using Eq.~\eqref{eq:trans}, the wave equation $\Phi_{tt}-\Phi_{xx}=\mathcal{S}_\Phi$ transforms into}
\begin{equation}
\begin{aligned}
(1-H^{2})\Phi_{\tau\tau}&+2HG\Phi_{\tau\rho}-G^{2}\Phi_{\rho\rho}
\\[1pt]
&\quad+G H_{,\rho}\Phi_{\tau}-G G_{,\rho}\Phi_{\rho}=\mathcal{S}_\Phi.
\end{aligned}
\label{eq:layer-general}
\end{equation}
In the hyperboloidal layer, substituting $H=1-G$ and dividing by $G$ yields
\begin{equation}
\begin{aligned}
(2-G)\Phi_{\tau\tau}&+2H\Phi_{\tau\rho}-G\Phi_{\rho\rho}
\\[1pt]
&\quad+H_{,\rho}\Phi_{\tau}-G_{,\rho}\Phi_{\rho}=\frac{\mathcal{S}_{\Phi}}{G},
\end{aligned}
\label{eq:layer}
\end{equation}
which remains regular provided the source satisfies $\mathcal{S}_{\Phi}=\mathcal{O}(G)$.
{For the linear wave equation~\eqref{eq:linmaster}, $\mathcal{S}_\psi=-V_{\rm eff}\psi$, and the potential term has the finite limit}
\begin{equation}
{\lim_{z\to -\infty}\frac{V_{\mathrm{eff}}}{G}=\frac{m\,\alpha_\kappa}{W^2},}
\label{eq:VGend}
\end{equation}
with $\alpha_{\kappa}$ defined in Eq.~\eqref{eq:Valpha} and $W$ the width of the AdS$_2$ layer.
Similarly, the nonlinear source factor in Eqs.~\eqref{eq:nonlinSa} and~\eqref{eq:nonlinSchi} has the regular horizon limit
\begin{equation}
\lim_{\rho\to S}\frac{\mathrm{e}^{2A_{0}}}{G}
=\frac{m}{k^{2}(\alpha+\beta)^{2}W^{2}}.
\end{equation}
The factor $(\alpha+\beta)^{-2}$ follows from the asymptotic relation $D/x\to\alpha+\beta$ at fixed hyperboloidal time $\tau$, for which $t/x\to 1$ as $x\to\infty$.

{In the outward compactified coordinate $\rho$, the null characteristics of Eq.~\eqref{eq:layer-general} have coordinate speeds}
\begin{equation}
c_{\mathrm{out}}=\frac{G}{1-H},\qquad
c_{\mathrm{in}}=-\frac{G}{1+H}.
\label{eq:char-speeds}
\end{equation}
{On the hyperboloidal slices in an AdS$_2$ layer, $H=1-G$ reduces these speeds to}
\begin{equation}
c_{\mathrm{out}}=1,\qquad
c_{\mathrm{in}}=-\frac{G}{2-G}.
\end{equation}
At the Poincar\'e horizon $\mathcal{H}_{\mathrm{P}}$ (where $G=0$), the outgoing characteristic propagates outward at unit speed ($c_{\mathrm{out}}=1$), while the incoming characteristic is frozen ($c_{\mathrm{in}}=0$).
The Poincar\'e horizon $\mathcal{H}_{\mathrm{P}}$ is therefore an outflow boundary without any artificial boundary condition.

{On the constant-$t$ slices, $H=0$ instead gives
\begin{equation}
c_{\mathrm{out}}=G,\qquad c_{\mathrm{in}}=-G.
\end{equation}
These speeds are $\pm1$ in the central domain $\mathcal{D}_{\rm C}$, where $G=1$, and both tend to zero at spatial infinity $i^0$ as $G\to0$, which results in a loss of numerical resolution near the boundary.
Specifically, infinitely many oscillations accumulate near the domain boundary, a phenomenon known as the compactification problem~\cite{Zenginoglu:2010cq}.
However, introducing a hyperboloidal layer in the massive Minkowski region would lead to a singular coefficient $V_{\rm eff}/G$, since $V_{\rm eff}\to\mu^2\ne0$ while $G\to0$.
Although massive fields can decay toward future null infinity rapidly enough to offset the divergence of the mass-term coefficient~\cite{Winicour:1988massive}, numerical evolutions on compactified hyperboloidal slices have exhibited a loss of long-term convergence and high-frequency reflections propagating back into the interior~\cite{Gautam:2021sbp}.
We therefore retain constant-$t$ slices in this region.
We find that, with sufficient numerical resolution near $i^0$, the solutions in the other domains ($\mathcal{D}_{\rm C}$ and $\mathcal{D}_{\rm L}$) remain effectively unaffected by the compactification problem over a resolution-dependent time interval.
}

\subsection{First-order characteristic form} \label{sec:char}

For a method-of-lines discretization, we rewrite the wave equation in terms of physical characteristic variables (see Ref.~\cite{Zenginoglu:2010zm} for a related hyperboloidal test-field implementation in three spatial dimensions)
\begin{equation}
w_{\mathrm{out}}=\Phi_{t}-\Phi_{x}, \quad w_{\mathrm{in}}=\Phi_{t}+\Phi_{x},
\label{eq:w}
\end{equation}
which satisfy the characteristic advection equations
\begin{align}
\partial_{\tau}w_{\mathrm{out}}+c_{\mathrm{out}}\,\partial_{\rho}w_{\mathrm{out}}&=\frac{\mathcal{S}_\Phi}{1-H},
\label{eq:wout}\\[3pt]
\partial_{\tau}w_{\mathrm{in}}+c_{\mathrm{in}}\,\partial_{\rho}w_{\mathrm{in}}&=\frac{\mathcal{S}_\Phi}{1+H}.
\label{eq:win}
\end{align}
Because $\mathcal{S}_\Phi$ depends on $\Phi$, the first-order system is closed by the field evolution equation
\begin{equation}
\partial_{\tau}\Phi=\frac{1}{2}\bigl(w_{\mathrm{out}}+w_{\mathrm{in}}\bigr).
\label{eq:Phi-evol}
\end{equation}
In the $\mathrm{AdS}_2$ hyperboloidal layer, $1-H=G$ and $1+H=2-G$, so the source term $\mathcal{S}_\Phi/(1-H)=\mathcal{S}_\Phi/G$ in Eq.~\eqref{eq:wout} remains regular at the Poincar\'e horizon by virtue of the finite limits established in Sec.~\ref{sec:tau}, while $\mathcal{S}_\Phi/(1+H)$ vanishes there together with $c_{\mathrm{in}}$.
This form avoids mixed time--space derivatives and makes the outflow structure
explicit, providing a common first-order upwind formulation for both the linear perturbations in Sec.~\ref{sec:linear} and the nonlinear collisions in Sec.~\ref{sec:nonlinear}.
\section{Linear evolution} \label{sec:linear}

In this section, we study the evolution of linear perturbations on the static kink background.
{In Sec.~\ref{sec:linear-scheme}, we discretize the AdS hyperboloidal and Minkowski spatial layers on one uniform grid.}
{In Sec.~\ref{sec:EFbalance}, we test the energy--flux balance on the complete mixed slice.
Kink ringing is presented in Sec.~\ref{sec:ring}.}

\subsection{Numerical scheme and interface smoothness} \label{sec:linear-scheme}

We discretize the full spatial domain on a uniform grid with spacing $h$\footnote{The grid spacing $h$ is distinct from the height function $h(x)$, which is always written with its argument $x$. In this section the default spacing is $h=d/32$.} in the signed coordinate
\begin{equation}
\hat{\rho}(z)=
\begin{cases}
\rho(z),&z\ge0,
\\
-\rho(-z),&z<0.
\end{cases}
\label{eq:linear-rho}
\end{equation}
{Note that, because the outward coordinate on this grid is $x=|z|$, the labels $(w_{\mathrm{out}},w_{\mathrm{in}})$ on $z<0$ are the globally left- and right-moving fields $\psi_{t}\pm\psi_{z}$ in the opposite order from $z>0$.
The Minkowski and AdS layers begin at $\hat{\rho}=R$ and $\hat{\rho}=-R$, respectively, and have compactified coordinate widths $W_{\rm M}$ and $W_{\rm A}$.
In our numerical evolutions, we use a large $W_{\rm M}$ to improve the numerical resolution near spatial infinity $i^0$ at fixed grid spacing $h$.
Spatial derivatives in Eqs.~\eqref{eq:wout} and~\eqref{eq:win} are then replaced by fourth-order one-point-upwind differences, biased toward decreasing $\rho$ for $w_{\mathrm{out}}$ and toward increasing $\rho$ for $w_{\mathrm{in}}$, with standard one-sided closures at the endpoints~\cite{LeVeque_2007}.

{To justify the stencil across either interface $\hat\rho=\pm R$, recall that $G=1$ in the central region and that, in the corresponding outward layer coordinate, Eq.~\eqref{eq:G} admits the expansion}
\begin{equation}
G=1-(m+1)y^{m}+\mathcal{O}(y^{2m}),
\quad y\to 0^{+}.
\end{equation}
{Thus, on the uniform grid in $\hat{\rho}$,} a grid point at distance $\mathcal{O}(h)$ from the interface is displaced by $\mathcal{O}(h^{m+1})$ from the spacetime location required by a finite-difference stencil without this $C^{m-1}$ interface.
A smooth field sampled at that node differs by the same order, thereby incurring an $\mathcal{O}(h^{m})$ error at the interface from either side for a finite-difference stencil of step size $h$.
The $\mathcal{O}(h^{m})$ error does not degrade the accuracy of a finite-difference stencil of order $q\le m$.

With the above spatial discretization, Eqs.~\eqref{eq:wout}--\eqref{eq:Phi-evol} (with $\Phi=\psi$) can be converted to a system of coupled ordinary differential equations in one time variable $\tau$, $\partial_\tau {\mathbf{u}}=\mathbf{L}\mathbf{u}$, with a matrix $\mathbf{L}$ obtained from the coefficients of the equations and the finite-difference stencil, and a state vector $\mathbf{u}(\tau)=(\mathbf{w}_{\mathrm{out}},\mathbf{w}_{\mathrm{in}},\boldsymbol{\psi})$ assembled from the grid values of the fields.
We integrate this system with a fourth-order time-symmetric Hermite rule, which, compared with a fourth-order Runge--Kutta (RK4) method, has no Courant limit, a smaller truncation error, and {preserves Noether charges of a conservative semi-discrete system over long times}~\cite{Markakis2019,OBoyle:2022yhp,Markakis:2023pfh}.

\subsection{Energy--flux balance law}
\label{sec:EFbalance}

\begin{figure}
\centering
\includegraphics[width=\columnwidth]{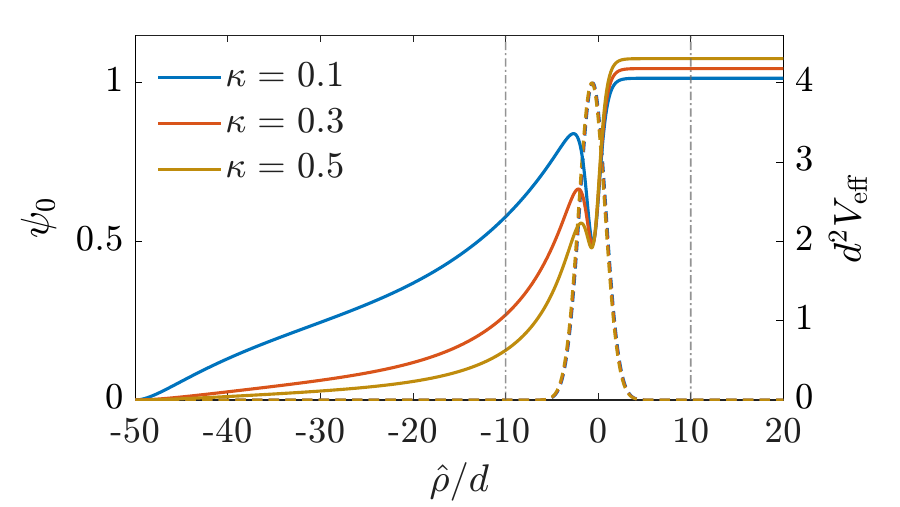}
\caption{
Effective potentials $V_{\rm eff}$ (solid, right axis) and Gaussian initial profiles (dashed, left axis) for $\kappa=0.1,0.3,0.5$.
Parameters are $R=10d$, $W_{\rm M}=640d$, and $W_{\rm A}=40d$, with $m=4$ in both layers and $h=d/32$.
Dash-dotted lines at $\hat{\rho}=\pm R$ bound the central domain, with the AdS hyperboloidal and Minkowski spatial layers to the left and right, respectively.
The potential vanishes at the {$\mathrm{AdS}_2$} Poincar\'e horizon ($\hat{\rho}/d=-50$) and approaches the Minkowski mass threshold $\mu^2$ at $i^0$ ($\hat{\rho}/d=650$).
The Gaussian profiles have width $\sigma=2d$ and centers at the local minima of $V_{\rm eff}$, $z_c/d\simeq-0.57489,-0.63578,-0.71643$ in order of increasing $\kappa$.
}
\label{fig:veff-init}
\end{figure}

\begin{figure*}[t]
\centering
{\includegraphics[width=\textwidth]{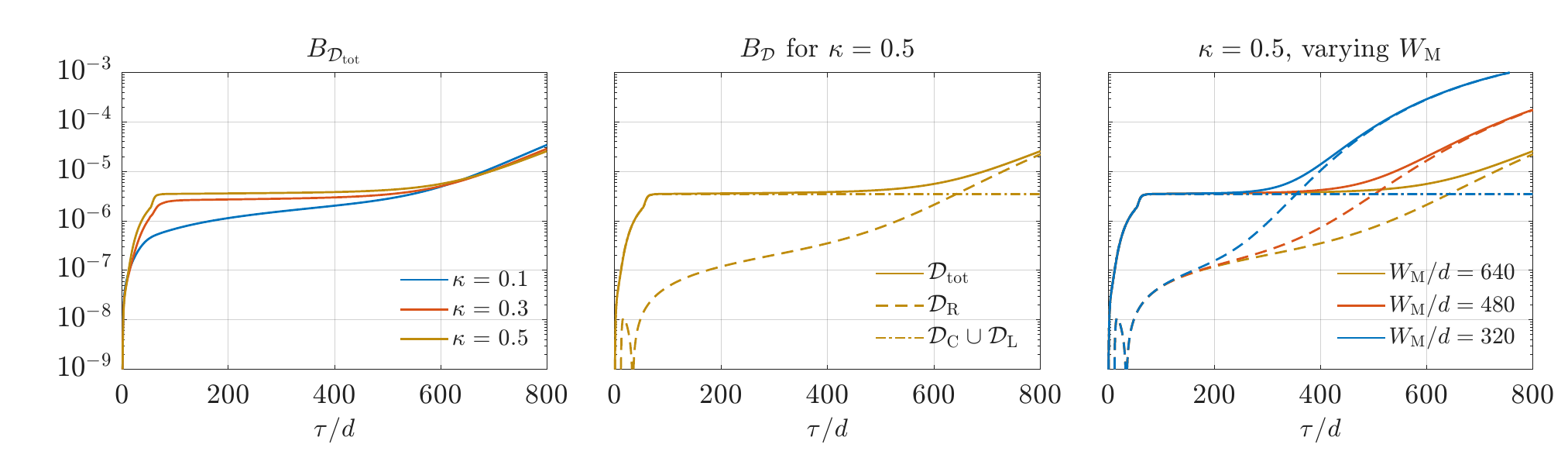}}
\caption{{Energy--flux balance diagnostics with Hermite stepping $\Delta\tau=h/2$.
Left: The residual of the total domain $B_{\mathcal D_{\rm tot}}$ for $\kappa=0.1$ (blue), 0.3 (red), and 0.5 (ochre).
Middle: $B_{\mathcal D}$ at $\kappa=0.5$ for $\mathcal D_{\rm tot}$ (solid), $\mathcal D_{\rm R}$ (dashed, Minkowski layer), and $\mathcal D_{\rm C}\cup\mathcal D_{\rm L}$ (dash-dotted, center plus AdS layer).
Right: $B_{\mathcal D_{\rm tot}}$ (solid), $B_{\mathcal D_{\rm R}}$ (dashed), and $B_{\mathcal D_{\rm C}\cup\mathcal D_{\rm L}}$ (dash-dotted) at $\kappa=0.5$ for $W_{\rm M}/d=640,480,320$, distinguished by color.
}}
\label{fig:blin}
\end{figure*}

\begin{figure}[t]
\centering
\includegraphics[width=\columnwidth]{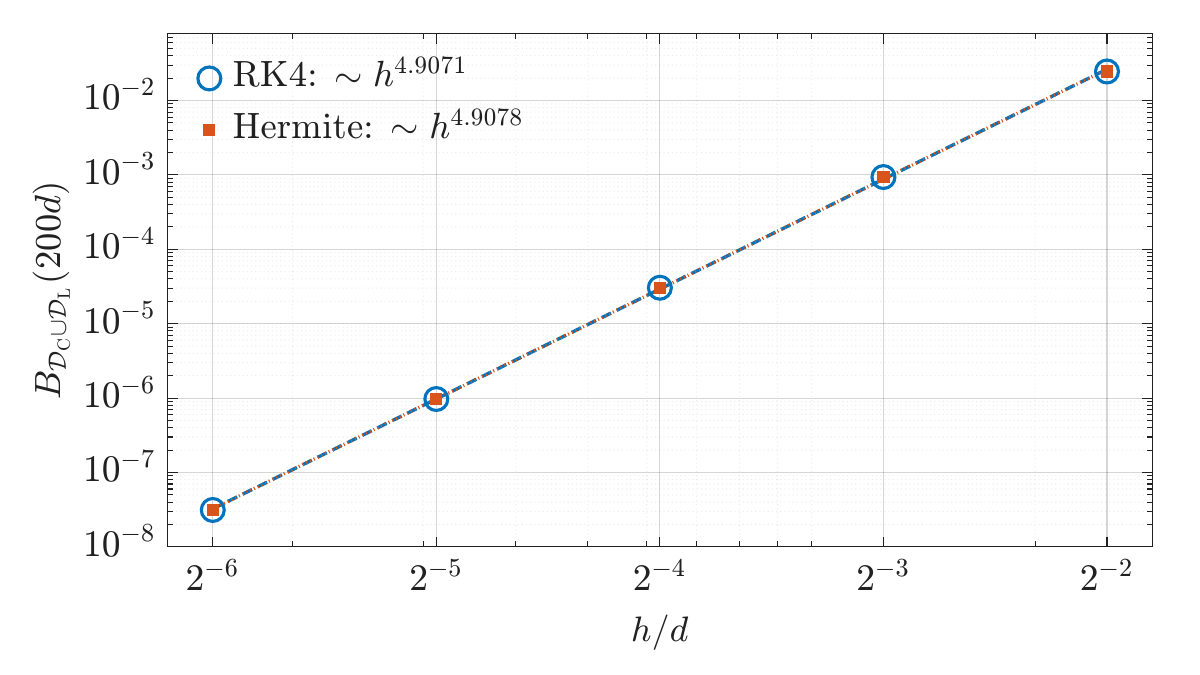}
\caption{Residual $B_{\mathcal D_{\rm C}\cup\mathcal D_{\rm L}}(\tau=200d)$ for $\kappa=0.1$ with {RK4 stepping $\Delta\tau=0.08h$ and Hermite stepping $\Delta\tau=h/2$}.
For these runs at $\tau=200d$, $B_{\mathcal D_{\rm C}\cup\mathcal D_{\rm L}}$ is about $5$--$13$ times $B_{\mathcal D_{\rm R}}$, as shown qualitatively in the middle panel of Fig.~\ref{fig:blin}.}
\label{fig:blin-h}
\end{figure}

{On the initial slice $\tau=0$, we prescribe a Gaussian in the physical conformal coordinate $z$,}
\begin{equation}
\begin{gathered}
\psi|_{\tau=0}=\psi_0(\hat{\rho})=\exp\!\left[-\left(\frac{z(\hat{\rho})-z_c}{\sigma}\right)^2\right],\\
\left.\partial_\tau\psi\right|_{\tau=0}=0.
\end{gathered}
\label{eq:psi0}
\end{equation}
{To excite a strong QBS response, we place the Gaussian center $z_c$ at a local minimum of $V_{\rm eff}$ and choose a relatively narrow width, so that the initial energy density is largely confined to the potential well.}

We evaluate $V_{\rm eff}$ by anchoring the conformal map at $\xi=z=0$, integrating it with fourth-order composite Simpson quadrature, and inverting it with spline interpolation.
The table is extended to cover every finite grid query, with no extrapolation; only the two infinite endpoints use their analytic limits.

Figure~\ref{fig:veff-init} displays the potential and initial data near the central domain and through the AdS layer.

{We first test the discrete evolution against the energy--flux identity.}
{Associated with the timelike Killing vector $(\partial_t)^a$, the linear master equation~\eqref{eq:linmaster} has energy density and flux density}
\begin{equation}
{e=\frac12\bigl(\psi_{t}^{2}+\psi_{z}^{2}+V_{\mathrm{eff}}\psi^{2}\bigr),
\qquad
j=-\psi_{t}\psi_{z},}
\end{equation}
{which satisfy}
\begin{equation}
{\partial_{t}e+\partial_{z}j=0.}
\label{eq:contej}
\end{equation}
{In the outward coordinate $\rho$ of each layer, the transformation~\eqref{eq:trans} puts Eq.~\eqref{eq:contej} in the form}
\begin{equation}
{\partial_{\tau}\mathcal{E}+\partial_{\rho}\mathcal{J}=0,}
\label{eq:contEI}
\end{equation}
{where, in terms of the physical characteristic variables in Eq.~\eqref{eq:w},}
\begin{equation}
{\begin{aligned}
\mathcal E&=\frac{(1-H)w_{\rm out}^2+(1+H)w_{\rm in}^2}{4G}
+\frac{V_{\rm eff}\psi^2}{2G},\\
\mathcal{J}&=\frac14\bigl(w_{\rm out}^2-w_{\rm in}^2\bigr).
\end{aligned}}
\end{equation}
{In the AdS$_2$ hyperboloidal layer, $H=1-G$ gives}
\begin{equation}
{\begin{aligned}
\mathcal E&=\frac14w_{\rm out}^2
+\frac{2-G}{4G}w_{\rm in}^2+\frac{V_{\rm eff}}{2G}\psi^2,\\
\mathcal{J}&=\frac14\bigl(w_{\rm out}^2-w_{\rm in}^2\bigr).
\end{aligned}}
\end{equation}
{The potential coefficient has the finite horizon limit in Eq.~\eqref{eq:VGend}.
For a regular outgoing solution at the horizon, $w_{\rm in}$ decays sufficiently rapidly that $\frac{2-G}{4G}w_{\rm in}^2\to0$, as verified numerically.
The horizon flux is therefore}
\begin{equation}
{\mathcal J_{\mathcal H}\coloneqq\left.\mathcal J\right|_{\mathcal H_{\rm P}}
=\left.\frac14w_{\rm out}^2\right|_{\mathcal H_{\rm P}}
=\left.\bigl(\partial_\tau\psi\bigr)^2\right|_{\mathcal H_{\rm P}}.}
\end{equation}
{In the Minkowski spatial layer, $H=0$ instead gives}
\begin{equation}
{\begin{aligned}
\mathcal E&=\frac{w_{\rm out}^2+w_{\rm in}^2}{4G}
+\frac{V_{\rm eff}}{2G}\psi^2,\\
\mathcal{J}&=\frac14\bigl(w_{\rm out}^2-w_{\rm in}^2\bigr).
\end{aligned}}
\end{equation}
As noted above, massive fields decay sufficiently rapidly at spatial infinity that $\left.\mathcal E\right|_{i^0}=0$ and $\left.\mathcal J\right|_{i^0}=0$.

The total slice energy is the sum of the central and layer contributions
\begin{equation}
E_{\mathcal D_{\rm tot}}(\tau)=\int_{\mathcal D_{\rm C}}e\,\dd z
+\int_{\mathcal D_{\rm L}}\mathcal E\,\dd\rho
+\int_{\mathcal D_{\rm R}}\mathcal E\,\dd\rho.
\label{eq:Elin}
\end{equation}
{Summing the local conservation laws cancels the interface fluxes and gives}
\begin{equation}
{\begin{aligned}
\frac{\dd E_{\mathcal D_{\rm tot}}}{\dd\tau}&=-\left.\mathcal J\right|_{\mathcal H_{\rm P}}-\left.\mathcal J\right|_{i^0}\\
&=-\mathcal J_{\mathcal H}\le0.
\end{aligned}}
\label{eq:dEdtopen}
\end{equation}
{To measure deviations from energy--flux balance in the numerical evolution, we monitor dimensionless integrated residuals for both the total domain and its subdomains.
For the total domain, the residual is}
\begin{equation}
{\begin{aligned}
B_{\mathcal D_{\rm tot}}(\tau)=\frac{1}{E_{\mathcal D_{\rm tot}}(0)}\Bigl|&E_{\mathcal D_{\rm tot}}(\tau)-E_{\mathcal D_{\rm tot}}(0)\\
&+\int_0^\tau\mathcal J_{\mathcal H}(\tau')\,\dd\tau'\Bigr|.
\end{aligned}}
\label{eq:Blin}
\end{equation}
For each subdomain $\mathcal D$, we similarly define $B_{\mathcal D}$ using its energy and net outward flux, with the same normalization $E_{\mathcal D_{\rm tot}}(0)$.

To evaluate these residuals, we compute the spatial integrals in Eq.~\eqref{eq:Elin} with fourth-order composite Simpson quadrature on the uniform signed grid.
Both endpoint and regional interface fluxes are integrated at every evolution step using the same time-symmetric fourth-order Hermite rule as the field evolution.

Figure~\ref{fig:blin} compares the full-domain and regional residuals $B_{\mathcal D}$ and their dependence on the Minkowski-layer width.
{At early times, the total residual $B_{\mathcal D_{\rm tot}}$ is dominated by the contribution from $\mathcal D_{\rm C}\cup\mathcal D_{\rm L}$, with a much smaller contribution from the Minkowski layer, since the initial energy is concentrated almost entirely in the center-plus-AdS region.}
At late times, the massive field propagating toward spatial infinity ($z\to+\infty$) becomes underresolved in the increasingly compressed compactified layer.
Consequently, the Minkowski contribution dominates the growth of $B_{\mathcal D_{\rm tot}}$, while the center-plus-AdS residual $B_{\mathcal D_{\rm C}\cup\mathcal D_{\rm L}}$ remains approximately constant.
{At fixed grid spacing $h$, a wider Minkowski layer improves the effective spatial resolution near $i^0$ and thereby helps suppress the late-time growth of the Minkowski residual $B_{\mathcal D_{\rm R}}$, as shown in the right panel.}

The convergence of the residual $B_{\mathcal D_{\rm C}\cup\mathcal D_{\rm L}}(\tau=200d)$ with grid spacing $h$ at $\kappa=0.1$ is shown in Fig.~\ref{fig:blin-h}.
For comparison, we also use the classical RK4 method, with fluxes integrated using the same four stage states and weights as the field evolution.
The two methods yield nearly identical residuals, both converging at nearly fifth order, which is the order of the leading dissipative error of the fourth-order upwind stencil.
Note that this $\mathcal{O}(h^{5})$ dissipative error is distinct from the leading truncation error of the stencil, which is dispersive and $\mathcal{O}(h^{4})$~\cite{LeVeque_2007}.

{We also vary the exponent $m$, using the same value in both layers.
As shown in Table~\ref{tab:blin-m}, increasing $m$ modestly reduces the residual at $\kappa=0.3,0.5$ but increases it at $\kappa=0.1$.
Given the increase at $\kappa=0.1$, we adopt $m=4$ as our standard choice.}

\begin{table}
\caption{{Total residual $B_{\mathcal D_{\rm tot}}(200d)$ for different values of the common layer exponent $m$.
The geometry and initial data are as in Fig.~\ref{fig:veff-init}, with $h=d/32$ and $\Delta\tau=h/2$ as in Fig.~\ref{fig:blin}.}}
\label{tab:blin-m}
\centering
{\setlength{\tabcolsep}{4pt}\begin{tabular}{cccc}
\toprule
$m$ & $\kappa=0.1$ & $\kappa=0.3$ & $\kappa=0.5$\\
\midrule
$4$ & $1.144\times10^{-6}$ & $2.724\times10^{-6}$ & $3.609\times10^{-6}$ \\
$6$ & $1.799\times10^{-6}$ & $2.443\times10^{-6}$ & $3.432\times10^{-6}$ \\
$8$ & $5.609\times10^{-6}$ & $2.268\times10^{-6}$ & $3.285\times10^{-6}$ \\
\bottomrule
\end{tabular}}
\end{table}

\subsection{Kink ringing}
\label{sec:ring}

\begin{figure*}
\centering
{\includegraphics[width=\textwidth]{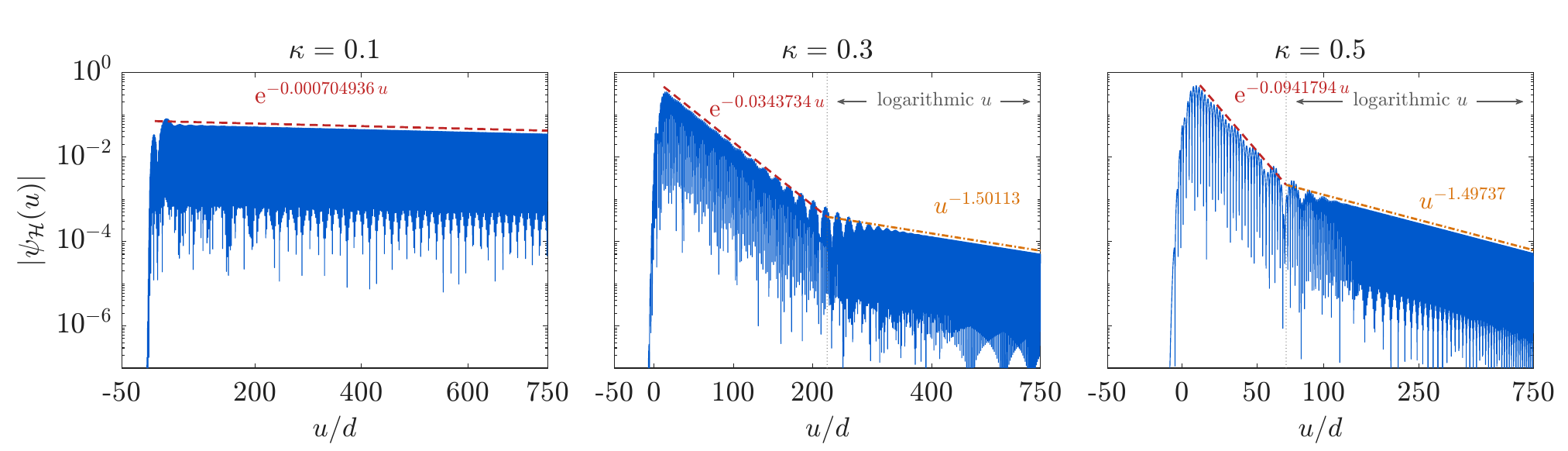}}
\caption{Poincar\'e-horizon {waveform magnitudes $|\psi_{\mathcal{H}}(u)|$} for $\kappa=0.1,0.3,0.5$ (left to right).
The grid spacing is $h=d/32$.
At the horizon, $u=\tau-(R+W_{\rm A})=\tau-50d$.
The time axis is linear for $\kappa=0.1$; for $\kappa=0.3,0.5$, it changes continuously from linear to logarithmic at the dotted lines, $u/d\simeq218.46,69.68$, respectively.
Red dashed curves show QBS exponential references with the annotated decay rates, while orange dash-dotted curves show fitted power-law tail envelopes in $u$, with the annotated exponents.
}
\label{fig:qbs}
\end{figure*}

\begin{table*}
\caption{{Least-damped QBS frequencies $\omega=\omega_R-i\Gamma$ extracted from the horizon waveforms $\psi_{\mathcal{H}}(u)$ in Fig.~\ref{fig:qbs} and independent frequency-domain calculations (Appendix~\ref{app:ecs}).
The fitting windows are $u/d\in[350,750]$, $[50,110]$, and $[20,50]$ for $\kappa=0.1,0.3,0.5$, respectively.
}}
\label{tab:qbs}
\centering
{\begin{tabular}{ccccccc}
\toprule
 & \multicolumn{2}{c}{time domain} & \multicolumn{2}{c}{frequency domain} & \multicolumn{2}{c}{relative difference}\\
\cmidrule(lr){2-3}\cmidrule(lr){4-5}\cmidrule(lr){6-7}
$\kappa$ & $\omega_Rd$ & $\Gamma d$ & $\omega_Rd$ & $\Gamma d$ & $|\Delta\omega_R|/\omega_R$ & $|\Delta\Gamma|/\Gamma$\\
\midrule
$0.1$ & $1.70583$ & $7.049\times10^{-4}$ & $1.70583$ & $7.049\times10^{-4}$ & $1.75\times10^{-8}$ & $3.98\times10^{-6}$ \\
$0.3$ & $1.63666$ & $3.437\times10^{-2}$ & $1.63666$ & $3.437\times10^{-2}$ & $8.98\times10^{-9}$ & $2.80\times10^{-7}$ \\
$0.5$ & $1.57792$ & $9.418\times10^{-2}$ & $1.57792$ & $9.418\times10^{-2}$ & $1.59\times10^{-8}$ & $9.26\times10^{-7}$ \\
\bottomrule
\end{tabular}}
\end{table*}

Having validated the energy--flux balance, in the hyperboloidal scri-fixing gauge, we can extract the Poincar\'e-horizon waveforms $\psi_{\mathcal H}(u)=\left.\psi\right|_{\mathcal H_{\rm P}}$ directly, as shown in Fig.~\ref{fig:qbs}.
The kink ringing exhibits exponentially decaying sinusoids after the prompt response.
We extract their frequencies from the Poincar\'e-horizon waveforms by the matrix pencil method {\cite{Berti:2007dg}} and compare them with the eigenvalues of the Schr\"odinger-like equation (see Appendix~\ref{app:ecs}).
The extracted frequencies agree closely with the least-damped QBSs (see Table~\ref{tab:qbs}).
For $\kappa=0.3$ and $0.5$, we also observe oscillating power-law tails $\sim u^{-3/2}\sin(\mu u)$ after the quasi-bound ringing, whose form coincides with the spherical intermediate late-time tails of massive scalar perturbations in a black-hole spacetime {\cite{Hod:1998ra}}.
These linear tests confirm that the hyperboloidal-layer scheme accurately captures both the horizon waveforms and the least-damped QBS frequencies, establishing a validated baseline for the fully nonlinear K$\bar{\mathrm{K}}$ collisions in Sec.~\ref{sec:nonlinear}.

\section{Fully nonlinear evolution} \label{sec:nonlinear}

In this section, we evolve the fully nonlinear K$\bar{\mathrm{K}}$ collision on the two-sided hyperboloidal domain.
In Sec.~\ref{sec:scheme}, we construct the numerical scheme, from the symmetric initial data and the half-domain reduction to the center--layer interface matching.
In Sec.~\ref{sec:constraints}, we monitor the constraint violation during the numerical evolution, and in Sec.~\ref{sec:fluxbal}, we establish and test a nonlinear energy--flux balance law.
In Sec.~\ref{sec:radiation}, we extract the radiation emitted by the collision at the Poincar\'e horizon and show, on the proper clock of the emitter, numerical evidence of QBS leakage for the 2-bounce, 1-bounce, and long-lived bion outcomes.
Finally, in Sec.~\ref{sec:late}, we investigate the late-time geometry of the spacetime.

\subsection{Numerical scheme} \label{sec:scheme}

\subsubsection{Symmetric initial data and the half domain}

To study symmetric collisions, we choose the initial data $\{\phi,\phi_\tau,A,A_\tau\}|_{\tau=0}$ to be a boosted K$\bar{\mathrm{K}}$ superposition: a kink of velocity $v$ centered at $z=-z_{0}$ and an antikink of velocity $-v$ centered at $z=+z_{0}$ (see Ref.~\cite{He:2026mvn} for details about the construction).\footnote{{We set $z_0=5d$ by default in this paper.}}
Using this symmetry about $z=0$, we evolve only the half $z\ge 0$ of the domain in Fig.~\ref{fig:penrose}: the right half of $\mathcal{D}_{\rm C}$, $\rho=z\in[0,R]$, together with the right exterior $\mathcal{D}_{\rm R}$, $\rho\in[R,S]$.

On the central domain $z\in[0,R]$, the initial data are prescribed at $t=\tau=0$.
On the right exterior layer $\rho\in[R,S]$, the slice $\tau=0$ corresponds to physical time $t=x(\rho)-\rho$, so the boosted kink and antikink profiles are evaluated at the rest-frame arguments $\gamma\bigl[x(\rho)+z_{0}-v(x(\rho)-\rho)\bigr]$ and $\gamma\bigl[x(\rho)-z_{0}+v(x(\rho)-\rho)\bigr]$, respectively.
In particular, the asymptotic $\mathrm{AdS}_2$ geometry on the right exterior is governed by the incoming antikink moving at velocity $-v$, which fixes $\beta=+\gamma v$ in Eq.~\eqref{eq:Ddef}.
Evaluating these profiles requires inverting the conformal coordinate map~\eqref{eq:Zdef}: we compute the integral~\eqref{eq:Zdef} with fourth-order composite Simpson's rule and obtain the inverse $z\mapsto\xi$ by cubic spline interpolation, tabulated over all finite grid nodes up to $\rho=S-h$ so that no extrapolation is needed.
The offset $C$ in Eq.~\eqref{eq:Ddef} is then fixed by matching the reference $A_{0}=-\ln(kD)$ to the superposition at the last finite exterior node $\rho=S-h$ on $\tau=0$, giving $a(S-h)=0$, while at the compactified endpoint $\rho=S$ ($z=+\infty$) the subtracted fields~\eqref{eq:sub} take the exact analytic values $\chi(S)=0$ and $a(S)=0$.

\subsubsection{Evolution scheme}

As mentioned in Sec.~\ref{sec:compact}, in the central domain the evolved fields are the conformal factor $A$ and the scalar $\phi$, as well as their outgoing and incoming characteristic fields defined in Eq.~\eqref{eq:w}. In the layer they are the vacuum-subtracted fields $a,\,\chi$ in Eq.~\eqref{eq:sub} and their characteristic fields, evolved via Eqs.~\eqref{eq:wout}--\eqref{eq:Phi-evol}.

The characteristics of $A$ and of $a$ differ by the null derivatives of the reference $A_{0}=-\ln(kD)$,
\begin{equation}
w^{a}_{\mathrm{out}}=w^{A}_{\mathrm{out}}-\frac{\alpha-\beta}{D},
\quad
w^{A}_{\mathrm{in}}=w^{a}_{\mathrm{in}}-\frac{\alpha+\beta}{D},
\label{eq:matchR}
\end{equation}
with $D=\alpha R+\beta\tau+C$ at the interface $z=R$.
Since $\chi=\phi+1$, the scalar null derivatives agree, $w^{\phi}_{\mathrm{out}}=w^{\chi}_{\mathrm{out}}$ and $w^{\phi}_{\mathrm{in}}=w^{\chi}_{\mathrm{in}}$.
At $z=R$, the center outgoing data set the layer outgoing data $(w^{a}_{\mathrm{out}}, w^{\chi}_{\mathrm{out}})$, and the layer incoming data set the center incoming data $(w^{A}_{\mathrm{in}}, w^{\phi}_{\mathrm{in}})$.

For symmetric evolution, the boundary conditions at $z=0$ are 
\begin{equation}
w^{A}_{\mathrm{out}}=w^{A}_{\mathrm{in}},\quad
w^{\phi}_{\mathrm{out}}=w^{\phi}_{\mathrm{in}},
\label{eq:match0}
\end{equation}
i.e., the outgoing fields are set equal to the incoming fields.

The nonlinear system is evolved in time by explicit RK4.
In this section, we set the Courant number 
\begin{equation}
 \frac{\Delta\tau}{h}=\frac{1}{4} < 
 \frac{1}{\max\{|c_{\mathrm{in}}|,|c_{\mathrm{out}}|\}} =1.
\end{equation}
{At each RK4 substep and after the completed step, we impose the conditions~\eqref{eq:matchR} and~\eqref{eq:match0}.}

The spatial discretization uses the same uniform spacing and fourth-order one-point-upwind stencil as in Sec.~\ref{sec:linear-scheme}, applied separately on the central domain $[0,R]$ and the exterior layer $[R,S]$ with one-sided closures at each subdomain's endpoints (including both sides of the interface $\rho=R$).
In this section the default spacing is $h/d=0.0125$.

For fixed resolution $h$, shifting the interface $R$ leaves the evolution almost unchanged.
However, once a large-amplitude field enters the layer, $W$ has to be wide enough to resolve that field.

\subsection{Constraint violation}
\label{sec:constraints}

\begin{figure*}[t]
\centering
\includegraphics[width=\textwidth]{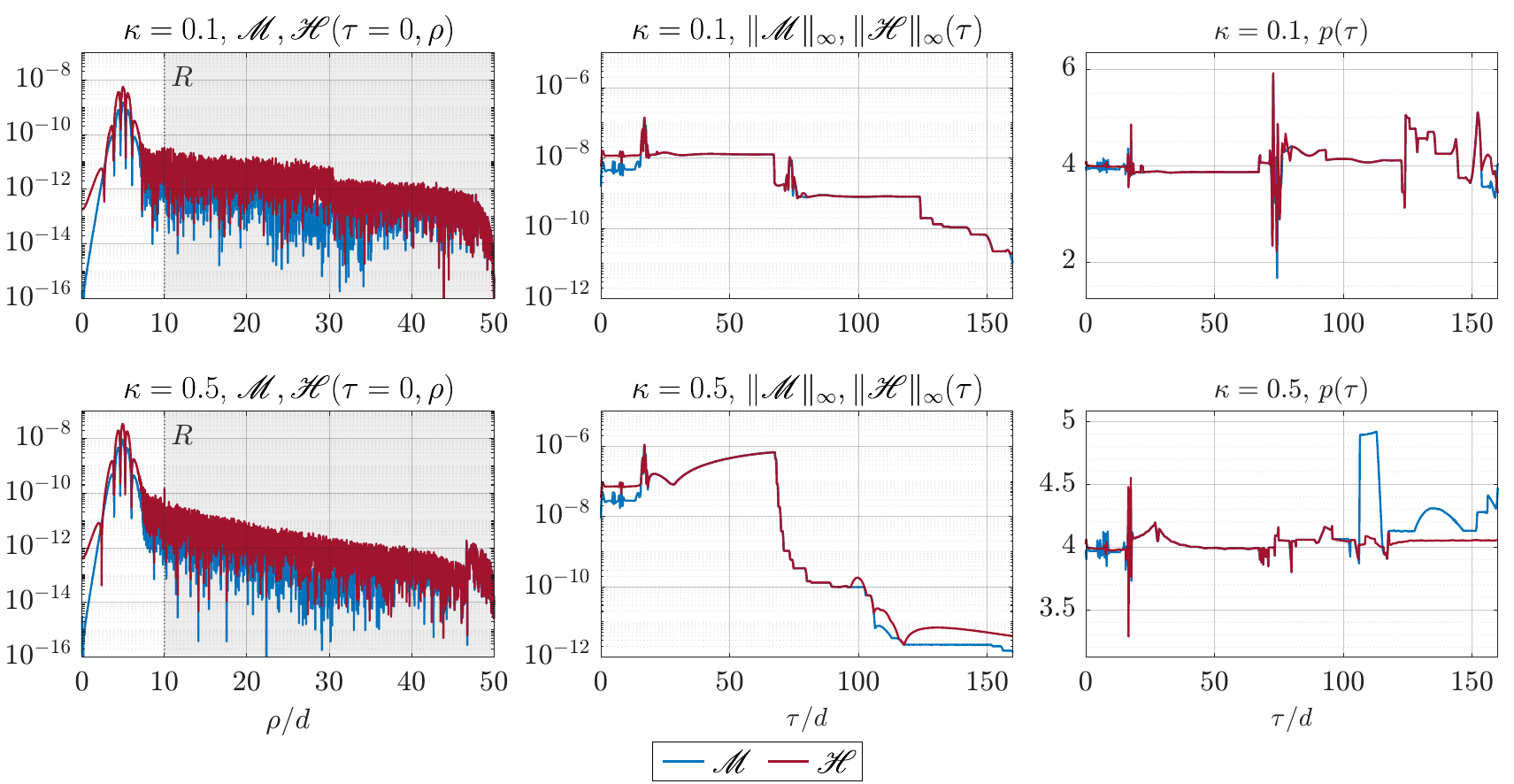}
\caption{Constraint violation for $\kappa=0.1$ (top) and $\kappa=0.5$ (bottom).
{Left}: $|\mathscr{M}|$ and $|\mathscr{H}|$ on the initial slice $\tau=0$.
The shaded band is the hyperboloidal layer, and the dotted line marks the interface $\rho=R$.
Middle: $L^{\infty}$ norms over the half domain $\rho\in[0,S]$ through $\tau=160d$.
Right: $L^{\infty}$ convergence order $p(\tau)$, with $h/d=0.0125$ and $0.025$.
Both evolutions use $v=0.25$, $R=10d$, and $W=40d$.
{The left and middle panels use $h/d=0.0125$.}
The largest initial violations are $|\mathscr{H}|=5.68\times10^{-9}$ ($\kappa=0.1$) and $3.41\times10^{-8}$ ($\kappa=0.5$), both at the antikink core $z=z_0$.
Through $\tau=160d$, the norms stay below $2\times10^{-6}$, peaking at $\|\mathscr{H}\|_{\infty}=1.42\times10^{-7}$ ($\kappa=0.1$) and $1.11\times10^{-6}$ ($\kappa=0.5$) near $\tau\approx 20d$, at the moment of the first K$\bar{\mathrm{K}}$ impact.}
\label{fig:constraints}
\end{figure*}

We test the numerical scheme by measuring the momentum constraint $\mathscr{M}$ [Eq.~\eqref{eq:M}] and the Hamiltonian constraint $\mathscr{H}$ [Eq.~\eqref{eq:H}].
{In the layer, $\mathscr{M}$ and $\mathscr{H}$ are computed from $(a,\chi)$ and their characteristic fields.}
{The reference contributions are proportional to $1/D$ or $1/D^{2}$ and vanish at $\rho=S$, so both constraints stay finite on the compactified boundary.}

Although the superposition initial data are not exactly constraint-solved, the initial constraint violation is small compared with its later values during the evolution.
As shown in Fig.~\ref{fig:constraints}, on the initial slice, the violation peaks at the $10^{-8}$ level at the antikink core $z=z_0$ and is elsewhere much smaller.
Using three resolutions, $h/d=0.05$, $0.025$, and $0.0125$, we find an $L^\infty$ self-convergence order of $3.99$ for the initial constraint profiles shown in Fig.~\ref{fig:constraints}.
During the evolution, the $L^\infty$ norms of $\mathscr{M}$ and $\mathscr{H}$ (the maxima over the center and the layer) remain nearly flat and even decrease markedly at late times, while jumping by about an order of magnitude at each $\mathrm{K}\bar{\mathrm{K}}$ collision.
The constraint violation here is much smaller than that in previous studies~\cite{Takamizu:2006gm,He:2026mvn}, where the computational domain is truncated by introducing an artificial timelike outer boundary and an approximate asymptotic boundary condition is required.

Figure~\ref{fig:constraints} also shows the effective $L^{\infty}$ convergence order $p(\tau)=\log_{2}(\|\cdot\|_{\infty,2h}/\|\cdot\|_{\infty,h})$ (where the dot stands for $\mathscr{M}$ or $\mathscr{H}$).
For the two resolutions shown in the figure, $p(0)$ ranges from $3.93$ to $4.02$.
Away from the collisions, the orders $p(\tau)$ stay near the theoretical value $4$, with transient fluctuations during the K$\bar{\rm K}$ collisions and at late times when the norms fall to the $10^{-11}$--$10^{-12}$ level.

\subsection{Nonlinear \texorpdfstring{energy--flux}{energy--flux} balance}
\label{sec:fluxbal}
{
The MMSS gravitational field equations admit a locally conserved matter current even in a dynamical spacetime~\cite{Mann:1992yv}.
Specifically, we define a vector $K^a$ in terms of the dilaton as
\begin{equation}
K^{a}=\epsilon^{ab}\nabla_{b}\mathrm{e}^{\varphi/2},
\label{eq:kodama}
\end{equation}
where $\epsilon_{ab}$ is the two-dimensional volume form, oriented by $\epsilon_{tx}=\mathrm{e}^{2A}$ in the outward coordinates.\footnote{$K^a$ can be viewed as a generalized Kodama vector, associated with the closed conformal Killing--Yano two-form $h_{ab}=-\mathrm{e}^{\varphi/2}\epsilon_{ab}$ through $K^a=\nabla_b h^{ba}$~\cite{Kinoshita:2024wyr}.}
The associated matter current $\mathcal{J}_{a}=\mathcal{T}_{ab}K^{b}$ is locally conserved on shell ($\nabla_a \mathcal{J}^{a}=0$), and the associated charge is
\begin{equation}
\mathcal{C}=\frac{1}{2\kappa}\mathrm{e}^{\varphi/2}(\nabla \varphi)^{2},
\label{eq:Casimir}
\end{equation}
satisfying $\mathcal{J}^{a}=\epsilon^{ab}\nabla_{b}\mathcal{C}$.

For the nonlinear K$\bar{\rm K}$ collisions in asymptotically AdS$_{2}$ spacetime, evaluating $\sqrt{-g}\,\mathcal{J}^{x}=\partial_t\mathcal{C}$ at the Poincar\'e horizon $\mathcal{H}_{\rm P}$ for regular outgoing fields (with $D w^a_{\mathrm{in}}\to 0$ and $w^\chi_{\mathrm{in}}\to 0$ as $\rho\to S$) gives the nonlinear charge--flux balance law
\begin{equation}
\partial_\tau\mathcal{C}_{\mathcal{H}}
=-\frac{k(\alpha+\beta)}{4}\,\mathrm{e}^{-a_{\mathcal H}}
\left(w^\chi_{\mathrm{out}}\right)^2\big|_{\mathcal{H}_{\rm P}},
\label{eq:Casimir-flux}
\end{equation}
where
\begin{equation}
\mathcal{C}_{\mathcal H}\coloneqq\lim_{\rho\to S}\mathcal{C}(\tau,\rho)
=\frac{2k(\alpha+\beta)}{\kappa}\,\mathrm{e}^{-a_{\mathcal H}}
w^a_{\mathrm{out}}\big|_{\mathcal H_{\rm P}}
\label{eq:Casimir-horizon}
\end{equation}
and $a_{\mathcal H}=a(\tau,\rho=S)$.

To interpret Eq.~\eqref{eq:Casimir-flux} as a nonlinear energy--flux balance law, consider $K^a$ on a uniformly boosted kink.
Let $T=\alpha t+\beta x$ and $X=\alpha x+\beta t+C$ be its rest-frame conformal coordinates, with $X$ increasing toward the AdS$_2$ end.
Equation~\eqref{eq:kodama} then gives $K_{\rm K}^{a}={ A_{\rm K}^\prime(\xi)}\,(\partial_T)^a$.
Note that $K_{\rm K}^{a}$ is not a Killing vector, but it is proportional to $(\partial_T)^a$ with the dimensionful factor {$k=\kappa/(3d)$} at $\mathcal{H}_{\rm P}$.
For a linear perturbation $\psi$ of a uniformly boosted kink, the energy--flux balance law~\eqref{eq:dEdtopen} associated with $\partial_T$ takes the form in the $(\tau,\rho)$ coordinates
\begin{equation}
\frac{\dd E_{\partial_T}}{\dd\tau}
=-\frac{\alpha+\beta}{4}\left(w^\psi_{\mathrm{out}}\right)^2\big|_{\mathcal H_{\rm P}}.
\label{eq:boosted-linear-flux}
\end{equation}
Here $E_{\partial_T}$ is the energy associated with $\partial_T$, obtained by integrating the corresponding energy density over a constant-$\tau$ slice extending from Minkowski spatial infinity to the Poincar\'e horizon, as in Sec.~\ref{sec:EFbalance}.
We therefore use $K^a/k$ as the energy generator at $\mathcal{H}_{\rm P}$.
Dividing Eq.~\eqref{eq:Casimir-flux} by $k$ gives the nonlinear energy--flux balance law
\begin{equation}
\begin{aligned}
\partial_\tau E_{\mathcal H}
&=-\frac{\alpha+\beta}{4}\,\mathrm{e}^{-a_{\mathcal H}}
\left(w^\chi_{\mathrm{out}}\right)^2\big|_{\mathcal{H}_{\rm P}}
\\
&\eqqcolon -\mathcal{F}_{\mathcal{H}}
\le 0,
\end{aligned}
\label{eq:nonlinE-flux}
\end{equation}
where $E_{\mathcal H}\coloneqq\mathcal{C}_{\mathcal H}/k$ has dimensions of energy ($d^{-1}$).
For a perturbation of amplitude $\varepsilon$, expanding Eq.~\eqref{eq:nonlinE-flux} using the horizon expansions $\mathrm{e}^{-a_{\mathcal H}}=1+\mathcal{O}(\varepsilon)$ and $w^\chi_{\mathrm{out}}=\varepsilon w^\psi_{\mathrm{out}}+\mathcal{O}(\varepsilon^2)$ recovers the linear energy--flux balance law~\eqref{eq:boosted-linear-flux} at the leading radiative order $\mathcal{O}(\varepsilon^2)$.
The agreement between the horizon fluxes supports interpreting $\mathcal{F}_{\mathcal{H}}$ as the nonlinear energy flux through the Poincar\'e horizon.
An equivalent derivation of Eq.~\eqref{eq:nonlinE-flux} can be obtained from the outgoing null constraint; see Appendix~\ref{app:null-constraint-flux} for details.}

In the symmetric half-domain evolution, we monitor the balance residual at the right horizon,
\begin{equation}
B_{\mathcal{H}}(\tau)=E_{\mathcal{H}}(\tau)-E_{\mathcal{H}}(0)+\int_{0}^{\tau}\mathcal{F}_{\mathcal{H}}(\tau')\,\dd\tau'.
\label{eq:nl-balance}
\end{equation}
{The time integral is accumulated with the same RK4 weights and stage states as the field evolution.}
Note that $a_{\mathcal{H}}=0$, $w^{a}_{\mathrm{out}}=0$, and $E_{\mathcal{H}}(0)=0$ on the initial slice $\tau=0$ for the exact vacuum reference, so $E_{\mathcal{H}}(\tau)\le 0$ measures minus the cumulative energy radiated through the right horizon.
Figure~\ref{fig:charge} shows the balance residual~\eqref{eq:nl-balance} for the evolutions shown in Fig.~\ref{fig:constraints}.
The residual $|B_{\mathcal{H}}|$ rises sharply as the radiation first reaches the endpoint, peaks during the burst, and remains stable afterward.

\begin{figure}
\centering
\includegraphics[width=\columnwidth]{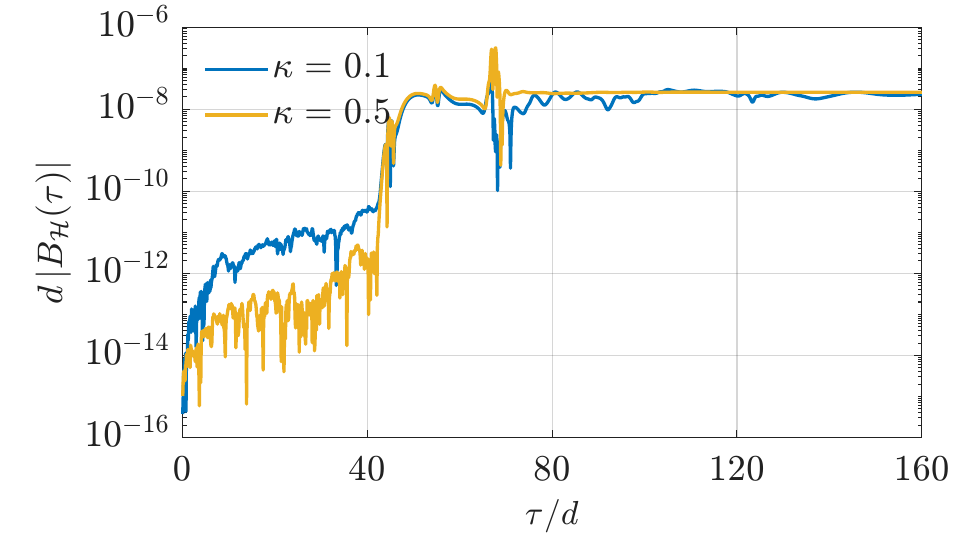}
\caption{Dimensionless right-horizon balance residual $d\,|B_{\mathcal H}(\tau)|$ from Eq.~\eqref{eq:nl-balance} for the evolutions in Fig.~\ref{fig:constraints}.
The residual peaks at $5.68\times10^{-8}$ for $\kappa=0.1$ (blue) and $3.10\times10^{-7}$ for $\kappa=0.5$ (ochre).
}
\label{fig:charge}
\end{figure}

\subsection{Radiation analysis and QBS leakage}
\label{sec:radiation}

\begin{figure*}
\centering
\includegraphics[width=\textwidth]{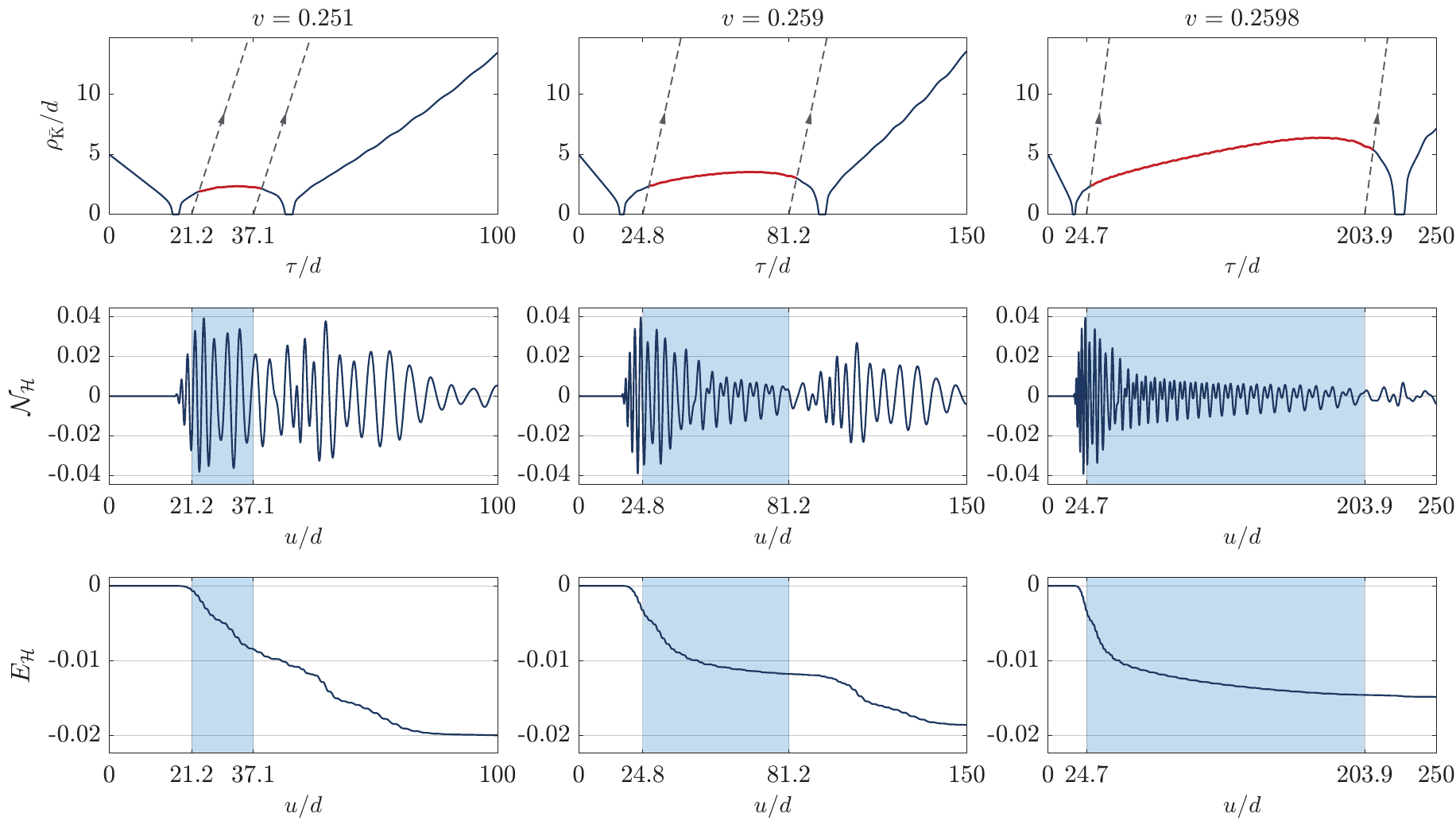}
\caption{Antikink trajectories $\rho_{\rm\bar{K}}(\tau)/d$, horizon news $\mathcal{N}_{\mathcal{H}}(u)$, and horizon energy $E_{\mathcal{H}}(u)$ of 2-bounce outcomes at $\kappa=0.1$, $R=10d$, $W=40d$.
Columns: $v=0.251$ (left), $0.259$ (middle), and $0.2598$ (right).
Top: antikink trajectory $\rho_{\rm\bar{K}}(\tau)/d$, drawn solid.
The red segment is the longest stretch with $|\dot\rho_{\rm\bar{K}}|\le 0.1$ between the two collisions.
Dashed arrows are the outgoing rays $u=\tau-\rho$ at the two edges of that stretch.
Middle: horizon news $\mathcal{N}_{\mathcal{H}}(u)$, shaded between the same rays.
Bottom: horizon energy $E_{\mathcal{H}}(u)\le 0$, integrated from $\partial_\tau E_{\mathcal{H}}=-\mathcal{F}_{\mathcal{H}}$, shaded on the same window.}
\label{fig:interim}
\end{figure*}

\begin{figure}
\centering
\includegraphics[width=\columnwidth]{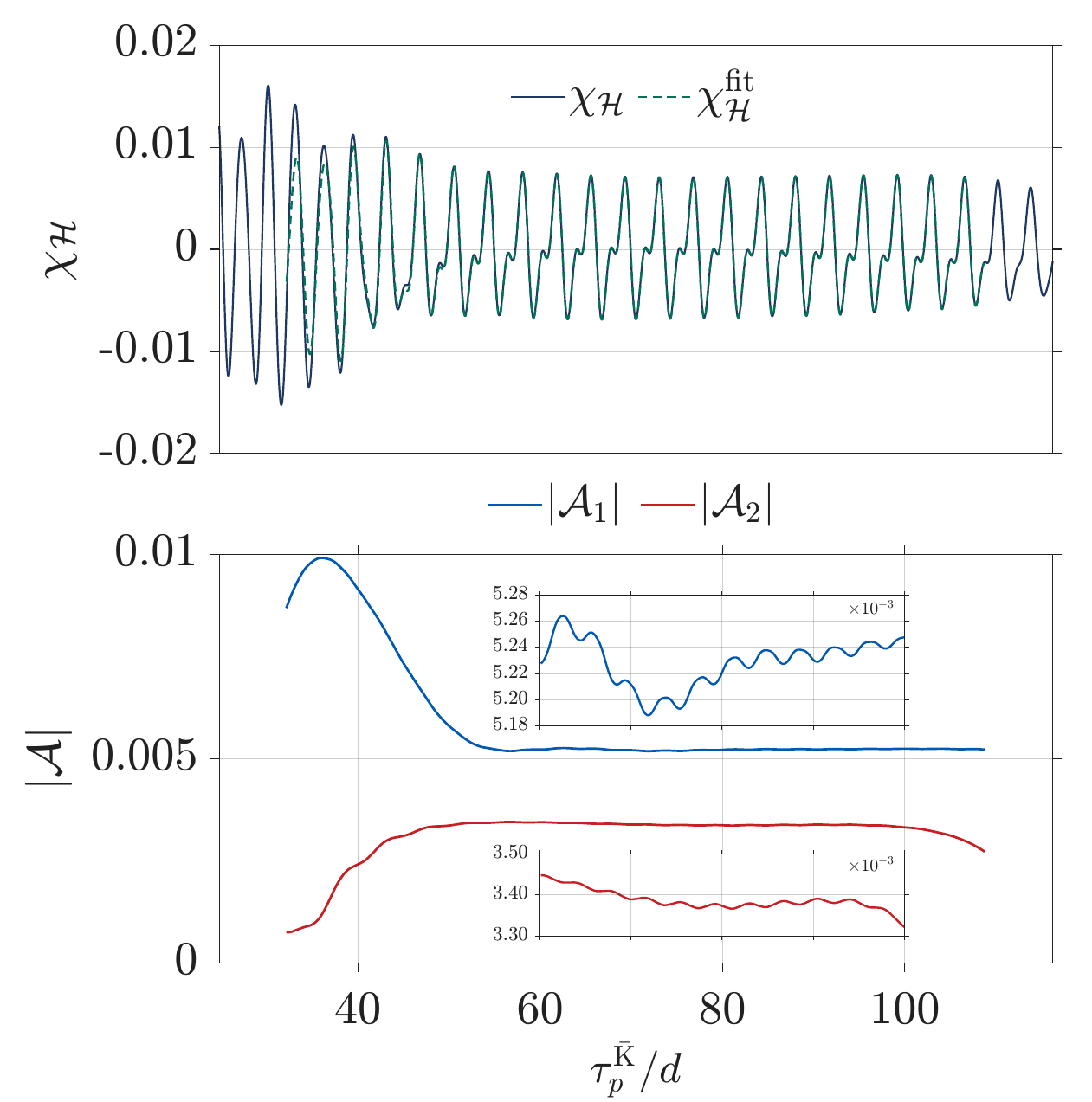}
\caption{Sliding heterodyne of $\chi_{\mathcal{H}}$ for the $v=0.2598$ window of Fig.~\ref{fig:interim}, on the kink clock $\tau_p^{\rm\bar{K}}$.
Top: $\chi_{\mathcal{H}}$ and $\chi_{\mathcal{H}}^{\mathrm{fit}}$ of Eq.~\eqref{eq:chiH-fit}, on the same $\tau_p^{\rm\bar{K}}/d$ axis as the bottom panel.
On $\tau_p^{\rm\bar{K}}/d\in[60,100]$ the pointwise residual $|\chi_{\mathcal{H}}^{\mathrm{fit}}-\chi_{\mathcal{H}}|$ is of order $10^{-5}$.
Bottom: On $\tau_p^{\rm\bar{K}}/d\in[60,100]$, as shown in the insets, $|\mathcal{A}_1|$ and $|\mathcal{A}_2|$ change by $1.5\%$ and $3.7\%$ of their means, which is the same order as the QBS decay over this interval: $\mathrm{e}^{-\Gamma\tau_p^{\rm\bar{K}}}$ drops by $2.8\%$ and $\mathrm{e}^{-2\Gamma\tau_p^{\rm\bar{K}}}$ by $5.5\%$.
}
\label{fig:chihet}
\end{figure}

The hyperboloidal method not only provides an accurate numerical evolution framework for the nonlinear dilaton-gravity field equations, but also allows us to extract the radiation from kink collisions at the asymptotic boundaries.

Let us recall the physical picture of the resonant energy-exchange mechanism of the K$\bar{\rm K}$ collision \cite{Campbell:1983xu}.
After the first K$\bar{\rm K}$ collision, {part of the incoming kinetic energy} is transferred to the internal DoF of the pair and to prompt radiation.
If the incoming velocity $v$ exceeds the critical velocity $v_c$, the pair escapes directly (hereafter a 1-bounce).
Below the critical velocity the pair stays bound.
If a subsequent collision is timed so as to satisfy the resonance condition, the pair reclaims the energy stored in the internal DoF and escapes after $n>1$ bounces; otherwise a bound state (\textit{bion}) forms.

Previous studies~{\cite{Dorey2018,Campos2020,He:2026mvn}} have argued qualitatively that the energy leakage from QNMs or QBSs contributes to the shift and narrowing of the bounce windows and to the increase of the critical velocity.
By virtue of the hyperboloidal layers, we can now {quantify the QBS leakage} by extracting the scalar radiation at the Poincar\'e horizon and resolving the energy it carries by frequency.

A subtlety of this spectral analysis in our model is that the kink collision changes the spacetime geometry itself.
The QBS excited by the collision is localized near the kink center and oscillates in the kink proper time~\cite{He:2026mvn}.
For $n$-bounce cases, we determine the antikink trajectory $\rho_{\rm\bar{K}}(\tau)$ by the {local} maximum of the matter energy density $\varrho$, defined as 
\begin{equation}
\varrho\coloneqq
{-}\mathcal{T}^{t}{}_{t}
=\frac{\mathrm{e}^{-2A}}{2}
\bigl(\phi_{t}^{2}+\phi_{x}^{2}\bigr)+V(\phi).
\end{equation}
Note that the kink and antikink positions are well defined only when the pair is sufficiently separated.
The antikink proper time along its worldline $(\tau,\rho_{\rm\bar{K}}(\tau))$ is
\begin{equation}
\dd\tau_p^{\rm\bar{K}}
=\mathrm{e}^{A(\tau,\rho_{\rm\bar{K}})}{\sqrt{(1-\dot\rho_{\rm\bar{K}})\!\left(1+\frac{2-G}{G}\dot\rho_{\rm\bar{K}}\right)}}\,\dd\tau,
\label{eq:taupK}
\end{equation}
where the dot is $\dd/\dd\tau$.
Along an outgoing characteristic, radiation emitted at $(\tau_{\mathrm{em}},\rho_{\rm\bar{K}}(\tau_{\mathrm{em}}))$ arrives at the Poincar\'e horizon at coordinate time $\tau_{\mathrm{re}}$, sharing the retarded time $u=\tau_{\mathrm{em}}-\rho_{\rm\bar{K}}(\tau_{\mathrm{em}})=\tau_{\mathrm{re}}-S$.
We therefore re-clock the horizon radiation to the antikink proper time $\tau_p^{\rm\bar{K}}$, in which both the gravitational effect (encoded in the conformal factor $\mathrm{e}^{A}$) and the Doppler effect (encoded in the motion $\dot\rho_{\rm\bar{K}}$ of the antikink) are taken into account.
For bions, the K$\bar{\rm K}$ pair remains tightly bound, so we approximate the emitting source as localized at the origin $z=0$.
The proper time there is
\begin{equation}
\tau_p^{\mathrm{em}}=\int_{0}^{\tau_\mathrm{em}}\mathrm{e}^{A({\tau',0})}\,\dd\tau',
\end{equation}
and we re-clock the horizon radiation to $\tau_p^{\mathrm{em}}$, with $u=\tau_{\mathrm{em}}=\tau_{\mathrm{re}}-S$ connecting each arrival to the emission event $(\tau_p^{\mathrm{em}},0)$.

{
To analyze the radiation in a certain window $u\in[u_{\rm{i}},u_{\rm{f}}]$, we resample the horizon news
\begin{equation}
\mathcal{N}_{\mathcal{H}}(u)
\coloneqq
\frac{\sqrt{\alpha+\beta}}{2}\,
\mathrm{e}^{-a_{\mathcal{H}}/2}\,
w^{\chi}_{\mathrm{out}}\Big|_{\mathcal{H}_{\rm P}},
\quad
\mathcal{F}_{\mathcal{H}}=\mathcal{N}_{\mathcal{H}}^{2},
\label{eq:horizon-news}
\end{equation}
on the proper clock $\tau_p$ by shape-preserving cubic interpolation, at the uniform spacing $\delta\tau_p$ equal to the median native sample spacing (for a bion, over the first $20d$ {of $\tau_p^{\mathrm{em}}$}).\footnote{Late in a bion window the origin lapse $\mathrm{e}^{A(0)}$ collapses, so the native proper-time spacing becomes very fine; a median over the whole window would then set $\delta\tau_p$ too small. Restricting the median to the first $20d$ {of $\tau_p^{\mathrm{em}}$} keeps a cadence representative of the early part of the window.}
The $N$ samples
$\mathcal{N}_{n}
=\mathcal{N}_{\mathcal{H}}\sqrt{\dd u/\dd\tau_p}
\big|_{\tau_p(u_{\rm i})+n\delta\tau_p}$,
$n=0,\dots,N-1$ (chosen so that $\mathcal{N}_{n}^{2}\,\delta\tau_p$ preserves the radiated energy $\mathcal{F}_{\mathcal{H}}\,\dd u$), are tapered by the Hann window $w_{n}=\sin^{2}\bigl(\pi n/(N-1)\bigr)$ {to suppress the Fourier sidelobes of the finite window}, and the Fourier transform is
\begin{equation}
\widetilde{\mathcal{N}}(\omega)
=\delta\tau_p\sum_{n=0}^{N-1}
\bigl(w_{n}\,\mathcal{N}_{n}\bigr)\,
\mathrm{e}^{-i\omega n\,\delta\tau_p}.
\label{eq:news-fourier}
\end{equation}
For the Hann-tapered samples, discrete Parseval gives
\begin{equation}
\delta\tau_p\sum_{n=0}^{N-1}w_n^2\mathcal{N}_n^2
=\Delta\omega\sum_{j=0}^{\lfloor N/2\rfloor}\mathcal{P}(\omega_{j}),
\label{eq:news-energy-clock}
\end{equation}
where $\omega_{j}=j\Delta\omega$, $\Delta\omega=2\pi/(N\delta\tau_p)$, and the one-sided energy spectral density is
\begin{equation}
\mathcal{P}(\omega_{j})=\frac{\bigl|\widetilde{\mathcal{N}}(\omega_{j})\bigr|^{2}}{\pi},
\label{eq:energy-spectrum}
\end{equation}
with half that weight at $\omega=0$ and, when $N$ is even, at the Nyquist frequency $\omega=\pi/\delta\tau_p$.
}

\paragraph{Leakage between two bounces.}

As mentioned before, we would like to verify the energy leakage from QBSs during the collision.
Below the critical velocity the K$\bar{\rm K}$ pair remains bound, and the QBS stores energy between collisions for $n$-bounce outcomes ($n>1$).
Let us focus on the 2-bounce collisions.
Between the first two collisions, we take the longest slow stretch of the trajectory ($|\dot\rho_{\rm\bar{K}}|\le 0.1$), drawn in red, as the analysis window.
As shown in Fig.~\ref{fig:interim}, the collisions give rise to intense prompt radiation.
Provided that the time interval between the two collisions is long enough, we will observe radiation emitted by the QBSs.
On the kink proper time $\tau_p^{\rm\bar{K}}$, the energy spectral densities $\mathcal{P}(\omega)$ of the three analysis windows are shown in the left panel of Fig.~\ref{fig:spec}.
As we can see, for a short inter-bounce interval, e.g., $\kappa=0.1,\,v=0.251$, the peak of $\mathcal{P}(\omega)$ is far away from the real part $\omega_R\simeq1.7058/d$ of the longest-lived QBS.
High-frequency prompt radiation dominates this window.
For a longer inter-bounce interval, e.g., $v=0.259$ and $v=0.2598$, the peak of the energy spectral density is very close to $\omega_R$, and there exists another peak close to $2\omega_R$, {the second harmonic driven by the nonlinear self-coupling of the QBS, which we call a quadratic quasi-bound state (QQBS).}
Although the real parts of other QBSs or QNMs are very close to the fundamental peak near $\omega_R$, the absolute values of their imaginary parts are much larger (see Table~\ref{tab:ecs-frequencies} in Appendix~\ref{app:ecs}).

To attribute the resonant peaks of $\mathcal{P}(\omega)$ to the longest-lived QBS and the QQBS, we extract their slowly varying amplitudes with a sliding-window heterodyne~\cite{Dupuis:2005xv,Bloomfield:2000} via a two-mode template of the horizon waveform $\chi_{\mathcal{H}}\coloneqq\chi|_{\mathcal{H}_{\rm P}}$\footnote{The energy exchange between different DoF during the collision is dynamical, and the assumption of time-dependent amplitudes is consistent with the CCM.}
\begin{equation}
\chi_{\mathcal{H}}^{\mathrm{fit}}=\mathrm{Re}
\left[
\mathcal{A}_1(\tau_p^{\rm\bar{K}})\mathrm{e}^{-i(\omega_R-i\Gamma)\tau_p^{\rm\bar{K}}}+\mathcal{A}_2(\tau_p^{\rm\bar{K}})\mathrm{e}^{-2i(\omega_R-i\Gamma)\tau_p^{\rm\bar{K}}}
\right],
\label{eq:chiH-fit}
\end{equation}
where $\mathcal{A}_1(\tau_p^{\rm\bar{K}})$ and $\mathcal{A}_2(\tau_p^{\rm\bar{K}})$ are the amplitudes of the QBS and the QQBS, and $\omega=\omega_R-i\Gamma$ is the frequency of the longest-lived QBS.
{Specifically, we slide a Hann window along the kink clock $\tau_p^{\rm\bar{K}}$ and write $\tau_c$ for the proper time at its center.}
{We choose its width empirically to be four QBS periods, $8\pi/\omega_R$.}
{The heterodyne on each window is}
\begin{equation}
{\mathcal{A}_1(\tau_c)
=\mathrm{e}^{\Gamma\tau_c}
\frac{2\sum_n \chi_{\mathcal{H}}(\tau_n)\,\mathrm{e}^{i\omega_R \tau_n}w_n}{\sum_n w_n},}
\label{eq:heterodyne}
\end{equation}
where the index $n$ runs over all samples $\tau_n$ inside the window, and $\mathcal{A}_2$ is the same sum at frequency $2\omega_R$ with the prefactor $\mathrm{e}^{2\Gamma\tau_c}$.
We also tried a least-squares fit based on the constant-amplitude assumption, but the fit was far worse than the heterodyne.
Time-dependent amplitudes also make the matrix pencil method unable to accurately extract the imaginary part of the mode.
{Figure~\ref{fig:chihet} shows the heterodyne for $\kappa=0.1$, $v=0.2598$: between the two collisions $|\mathcal{A}_1|$ first increases and then decreases to a nearly constant plateau.}
{While $|\mathcal{A}_1|$ decreases, $|\mathcal{A}_2|$ keeps increasing and likewise settles onto a nearly constant plateau.}
{On the plateau, both amplitudes still drift by a few percent, comparable to the drop of $\mathrm{e}^{-\Gamma\tau_p^{\rm\bar{K}}}$ and $\mathrm{e}^{-2\Gamma\tau_p^{\rm\bar{K}}}$ over the same interval, so the small $\Gamma$ at $\kappa=0.1$ stays mixed with the dynamical energy exchange.}
{Note that $|\mathcal{A}_2|$ is not much smaller than $|\mathcal{A}_1|$ on the plateau, and the factor of $(2\omega_R/\omega_R)^2=4$ from $\mathcal{N}_{\mathcal{H}}\propto\partial_{u}\chi_{\mathcal{H}}$ gives $4|\mathcal{A}_2|^2/|\mathcal{A}_1|^2\simeq 1.7$, so the $2\omega_R$ peak of $\mathcal{P}$ exceeds the $\omega_R$ peak in the left panel of Fig.~\ref{fig:spec} for $v=0.2598$.}

\begin{figure*}
\centering
\includegraphics[width=\textwidth]{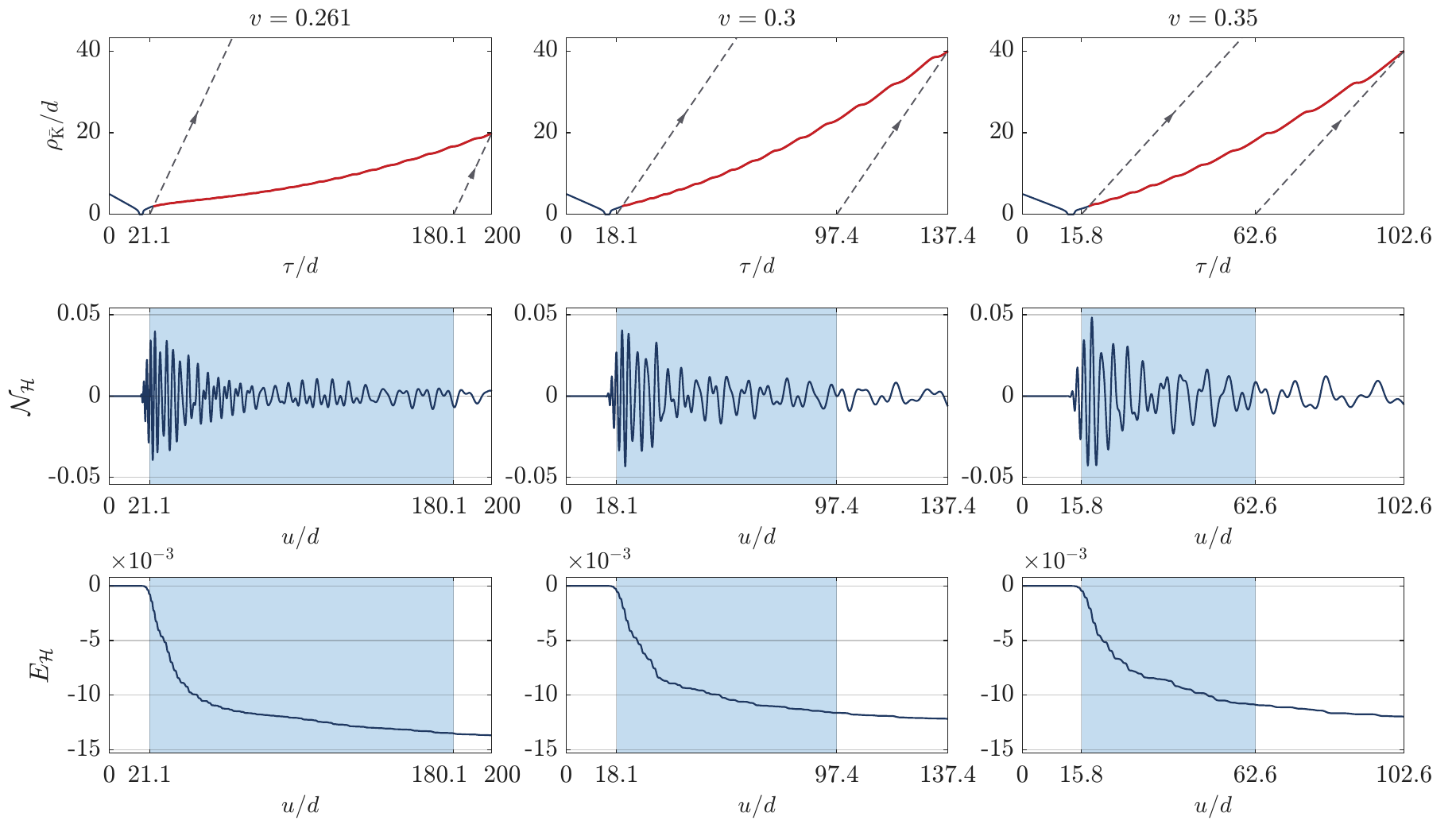}
\caption{Antikink trajectories $\rho_{\rm\bar{K}}(\tau)/d$ (top), horizon news $\mathcal{N}_{\mathcal{H}}(u)$ (middle), and horizon energy $E_{\mathcal{H}}(u)\le 0$ (bottom) for 1-bounce outcomes at $\kappa=0.1$.
Columns: $v=0.261$ ($R=30d$, $W=20d$, $\tau\le 250d$), $v=0.3$ ($R=40d$, $W=30d$, $\tau\le 207.4d$), and $v=0.35$ ($R=40d$, $W=30d$, $\tau\le 175d$).
Top: The red segment starts at the last crossing of $\rho_{\rm\bar{K}}=2d$.
Dashed arrows are the outgoing rays $u=\tau-\rho$ at the two edges of that segment.
}
\label{fig:aftersep}
\end{figure*}

\begin{figure*}
\centering
\includegraphics[width=0.49\textwidth]{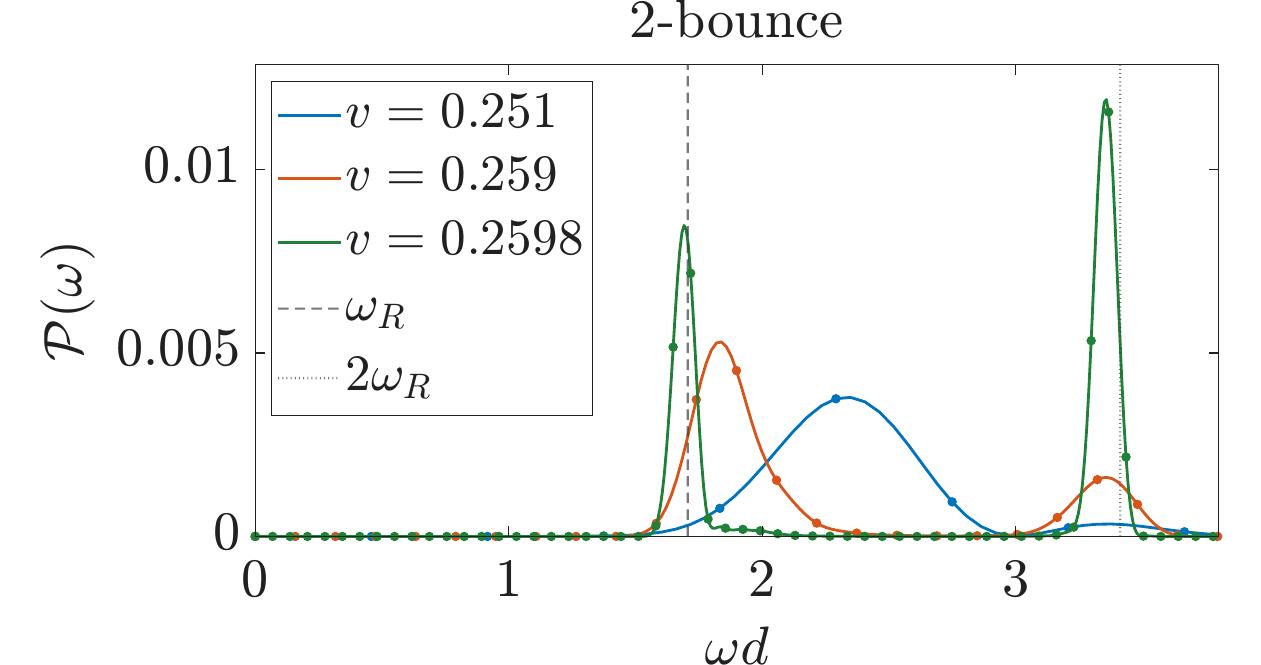}\hfill
\includegraphics[width=0.49\textwidth]{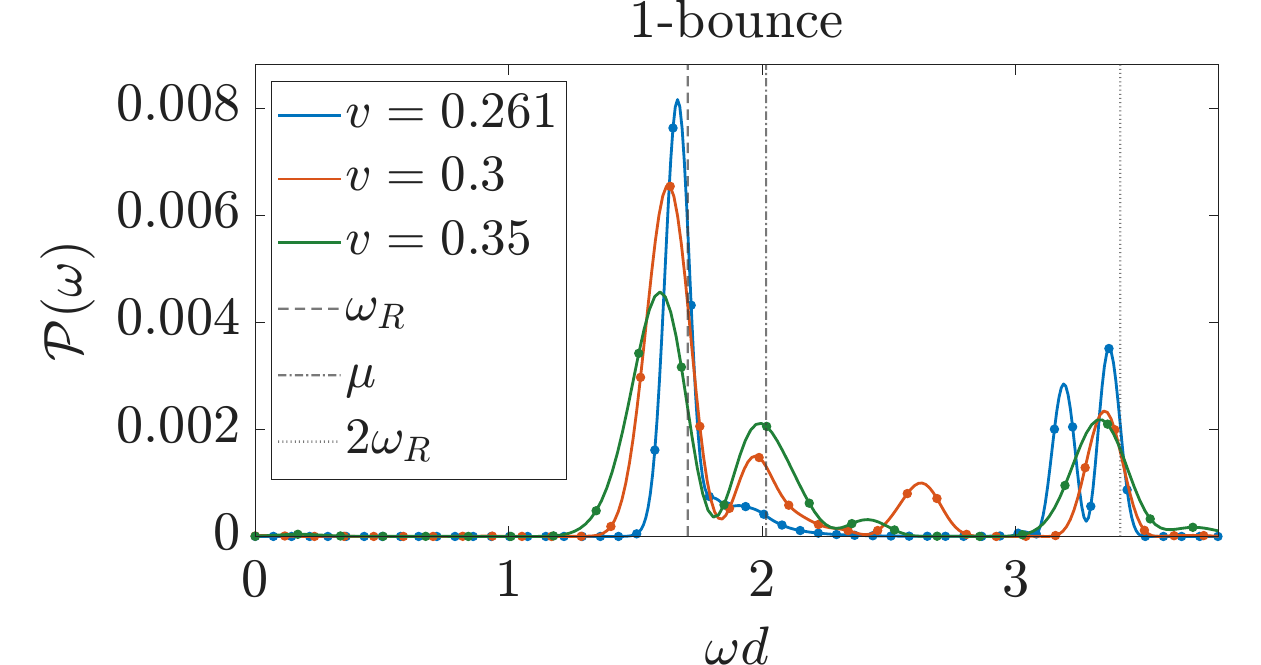}
\caption{Energy spectral density $\mathcal{P}(\omega)$ on the kink clock $\tau_p^{\rm\bar{K}}$.
Circles mark the discrete Fourier transform (DFT) bins $\omega_{j}$.
Left: the three 2-bounce windows of Fig.~\ref{fig:interim}.
Right: the 1-bounce windows of Fig.~\ref{fig:aftersep}.
Dashed: the real part $\omega_R$ of the longest-lived QBS.
Dotted: $2\omega_R$.
Dash-dotted, on the right panel: the mass threshold $\mu d=2.0148$ at $\kappa=0.1$.}
\label{fig:spec}
\end{figure*}
\paragraph{1-bounce and long-lived bions.}

\begin{figure*}
\centering
\includegraphics[width=\textwidth]{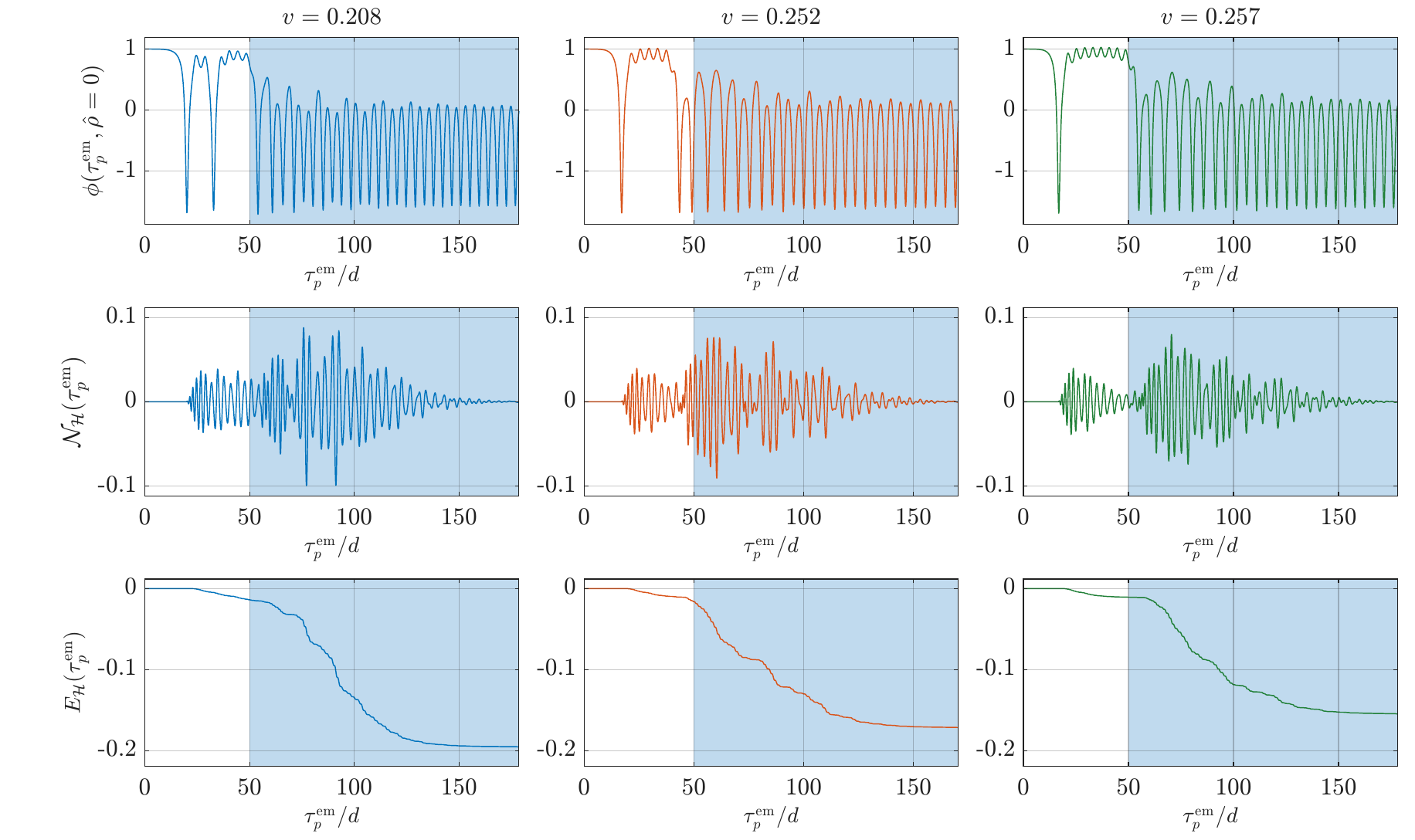}
\caption{Long-lived bions at $v=0.208$ (left), $0.252$ (middle), and $0.257$ (right), with $R=30d$, $W=20d$, $\kappa=0.1$, evolved to $\tau=3000d$.
Top: center waveform $\phi(\tau_p^{\mathrm{em}},\hat\rho=0)$.
Middle: horizon news $\mathcal{N}_{\mathcal{H}}(\tau_p^{\mathrm{em}})$.
Bottom: horizon energy $E_{\mathcal{H}}(\tau_p^{\mathrm{em}})\le 0$ on the same emission clock.
The shaded window starts at $\tau_p^{\mathrm{em}}=50d$ and runs to $\tau=3000d$, at $\tau_p^{\mathrm{em}}/d=178.6$ (left), $170.4$ (middle), and $178.1$ (right).
The largest horizon balance residual $d|B_{\mathcal{H}}|$ of Eq.~\eqref{eq:nl-balance} over this evolution is $3.75\times10^{-5}$, $2.32\times10^{-5}$, and $3.68\times10^{-5}$ for $v=0.208$, $0.252$, and $0.257$.}
\label{fig:bion}
\end{figure*}

\begin{figure*}
\centering
\includegraphics[width=0.49\textwidth]{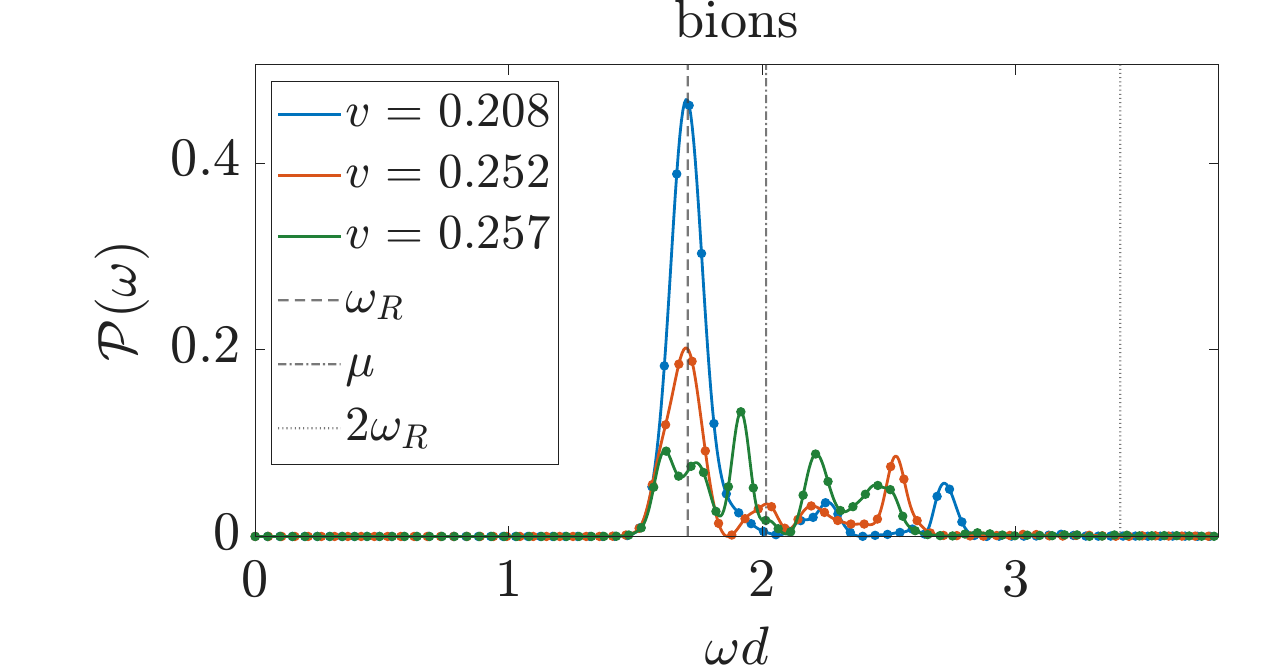}\hfill
\includegraphics[width=0.49\textwidth]{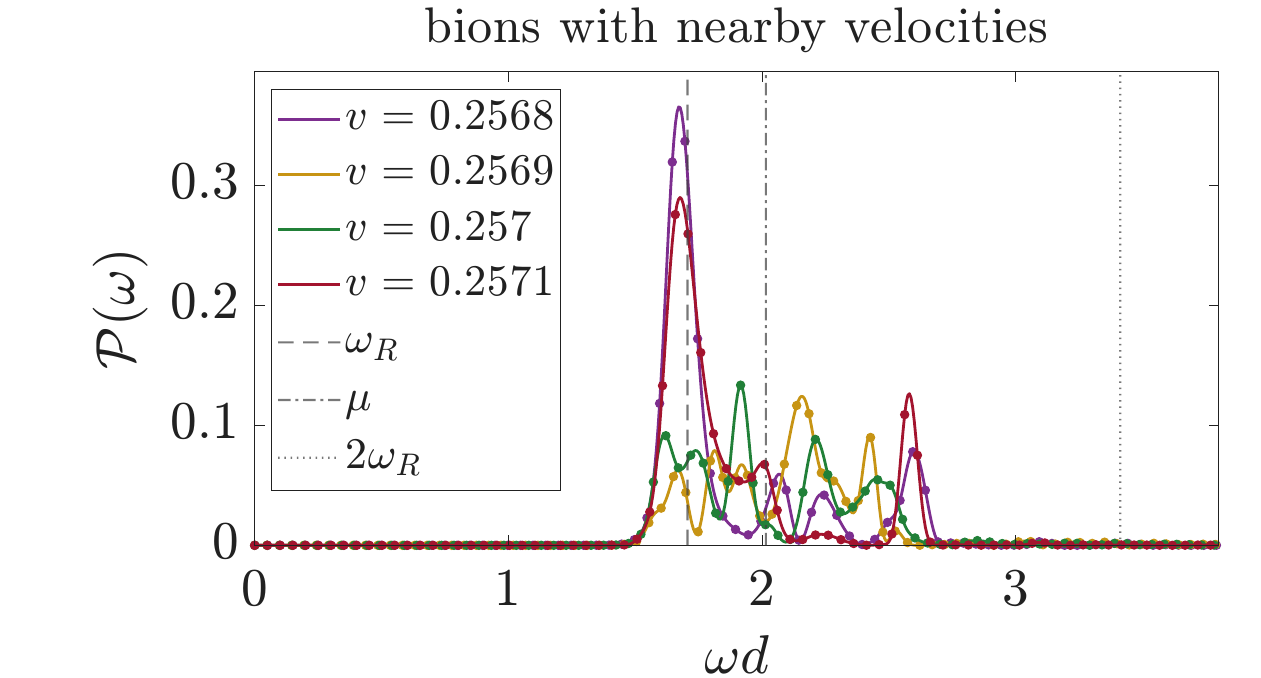}
\caption{Energy spectral density $\mathcal{P}(\omega)$ for long-lived bions on the emission clock $\tau_p^{\mathrm{em}}$.
Circles mark the DFT bins $\omega_{j}$.
Dashed: the real part $\omega_R$ of the longest-lived QBS.
Dotted: $2\omega_R$.
Dash-dotted: the mass threshold $\mu d=2.0148$ at $\kappa=0.1$.
Left: the three bion windows of Fig.~\ref{fig:bion}.
Right: four nearby bions with $v=0.2568$, $0.2569$, $0.257$, and $0.2571$.
{In both panels the window starts at $\tau_p^{\mathrm{em}}=50d$ and includes the horizon signal through $u=2950d$, received at $\tau=3000d$.}}
\label{fig:bion-spec}
\end{figure*}

We can also show that a K$\bar{\rm K}$ pair that separates after the first impact carries the QBS with it and that the long-lived bion states {radiate near $\omega_R$} as well.
For {the 1-bounce outcomes} at $\kappa=0.1$, Fig.~\ref{fig:aftersep} shows the horizon news $\mathcal{N}_{\mathcal{H}}(u)$ in the selected windows.
The energy spectral densities $\mathcal{P}(\omega)$ of these windows are shown in the right panel of Fig.~\ref{fig:spec}.
We can see that the main peaks are near the real part $\omega_R$ of the longest-lived QBS, and that subpeaks appear near the {second harmonic} $2\omega_R$.
Moreover, at higher velocities ($v=0.3$ and $0.35$), one can observe additional subpeaks near the effective mass $\mu$ of Eq.~\eqref{eq:mu2}.
We have verified that the escaping pair carries the QBS also at the stronger couplings $\kappa=0.3$ and $\kappa=0.5$.

For long-lived bions at $\kappa=0.1$, Fig.~\ref{fig:bion} shows the horizon news $\mathcal{N}_{\mathcal{H}}(\tau_p^{\mathrm{em}})$ in the selected windows.
The energy spectral densities $\mathcal{P}(\omega)$ of these windows are shown in the left panel of Fig.~\ref{fig:bion-spec}.
Again, we can see that the main peaks are near the real part $\omega_R$ of the QBS, except for the $v=0.257$ case.
In the right panel of Fig.~\ref{fig:bion-spec}, the dominant peaks lie near $\omega_R$ for $v=0.2568$ and $0.2571$.
For $v=0.2569$ and $0.257$ the dominant peaks lie at $\omega d\simeq2.15$ and $1.92$, respectively, with weaker peaks near $\omega_R$ in both cases.
In addition, there are several velocity-sensitive peaks that are not near the second harmonic $2\omega_R$ or the mass threshold $\mu$.
The chaotic bion spectra are not well understood, and we leave this for future study.\footnote{The chaotic nature of the bion was demonstrated by positive maximum Lyapunov exponents in Ref.~\cite{Anninos1991}.}

Finally, the bottom rows of Figs.~\ref{fig:interim}, \ref{fig:aftersep}, and \ref{fig:bion} show the evolution of {the horizon energy} in each collision.
{As expected, the horizon energy $E_{\mathcal{H}}\le 0$ of the bion decreases further (by roughly an order of magnitude) than that of the 1-bounce and 2-bounce outcomes.}

For stronger coupling $\kappa$, the computational costs of both finding 2-bounce outcomes and evolving a long-lived bion are enormous, as stronger QBS damping narrows the bounce windows and the coordinate size of the long-lived bion expands more rapidly.
We therefore show only the $\kappa=0.1$ results here.

\subsection{Late-time geometry of spacetime}
\label{sec:late}

\begin{figure}
\centering
\includegraphics[width=\columnwidth]{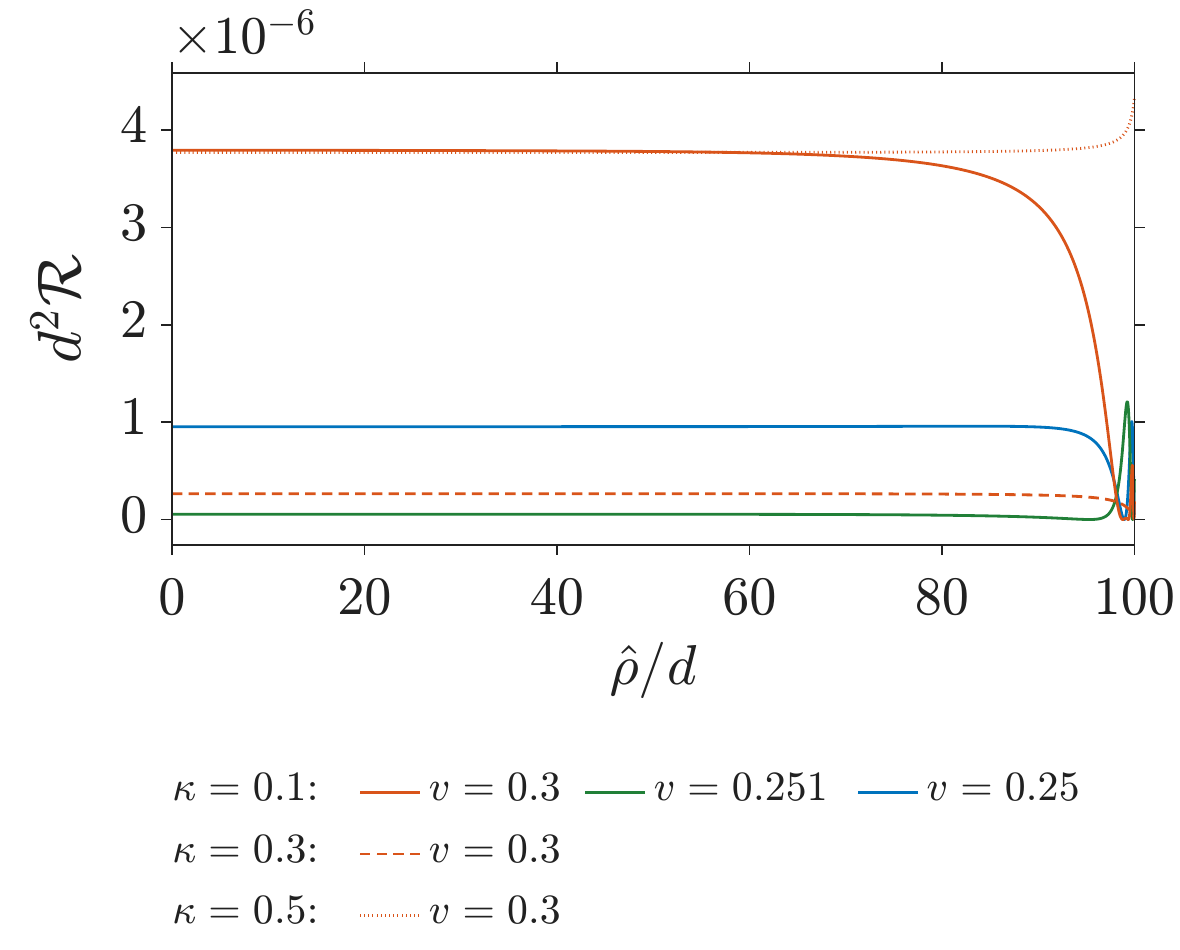}
\caption{Ricci scalar $\mathcal{R}$ on the half-domain slice $\hat{\rho}\ge0$ for $n$-bounce collisions at $\tau=5000d$ after the kinks have separated.
{When the kink and antikink leave through $\mathcal{H}_{\mathrm{P}}$, higher resolution is needed, so we set $W=80d$ here.}
The interface is at $R=20d$.
Here, $(\kappa,v)=(0.1,0.3)$, $(0.3,0.3)$, and $(0.5,0.3)$ are 1-bounce collisions, $(0.1,0.251)$ is a 2-bounce collision, and $(0.1,0.25)$ is a 3-bounce collision.
On this slice, proper distances from $\hat\rho=0$ to $\hat\rho/d=100$ are $\Delta\ell/d=0.2765$, $0.2594$, $0.1907$, $0.02065$, and $0.006658$ for $(\kappa,v)=(0.1,0.25)$, $(0.1,0.251)$, $(0.1,0.3)$, $(0.3,0.3)$, and $(0.5,0.3)$.
}
\label{fig:ricci}
\end{figure}

\begin{figure}
\centering
\includegraphics[width=\columnwidth]{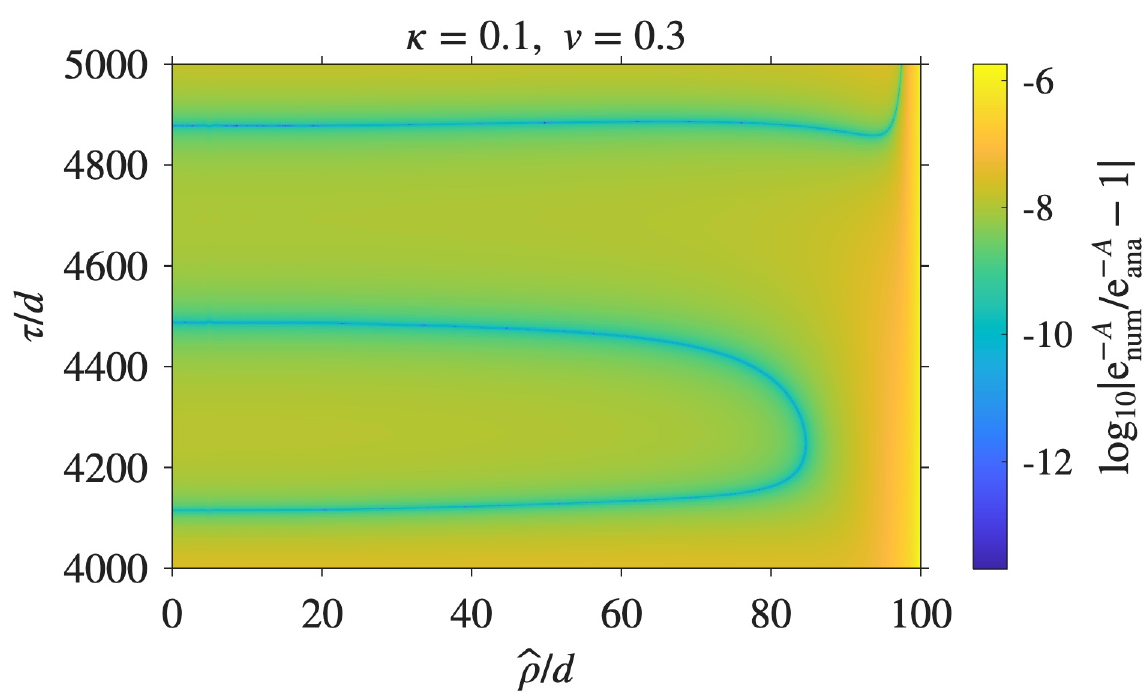}
\caption{
Logarithmic relative deviation between the numerical and analytical solution $\log_{10}\bigl|\mathrm{e}^{-A}_{\mathrm{num}}/\mathrm{e}^{-A}_{\mathrm{ana}}-1\bigr|$ for $\kappa=0.1$, $v=0.3$, at late times $\tau/d\in[4000,5000]$.
We fit all three coefficients freely to the origin history $\mathrm{e}^{-A(\tau,0)}$ over the same interval, obtaining $b_{2}d^{2}=6.016\times 10^{-5}$, $b_{1}d=1.384\times 10^{-2}$, and $b_{0}=0.7981$.
Among the evolutions in Fig.~\ref{fig:ricci}, this case has the largest relative deviation, reaching $10^{-5.75}$.
Narrow curves are zeros of the signed residual.
}
\label{fig:constpot}
\end{figure}

\begin{figure}[t]
\centering
\includegraphics[width=\columnwidth]{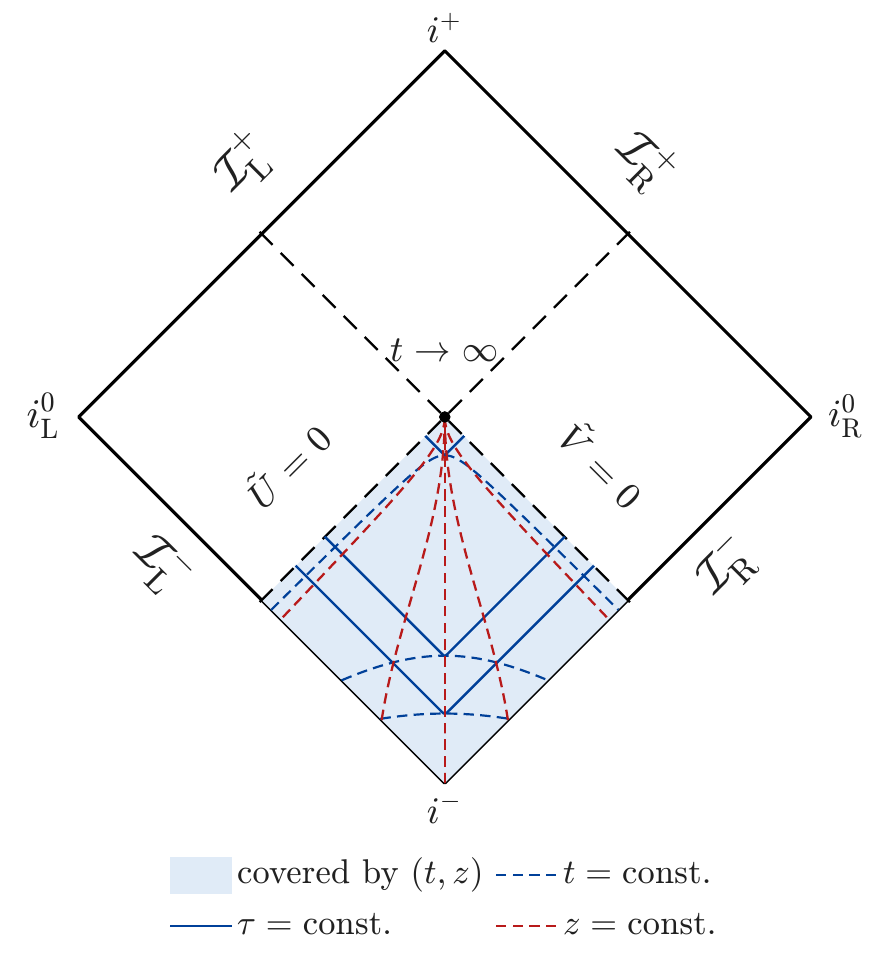}
\caption{
Minkowski Penrose diagram of the conformally flat chart $(t,z)$ for the analytical solution~\eqref{eq:constpot}, with the coefficients fitted in Fig.~\ref{fig:constpot}, $b_{2}d^{2}=6.016\times10^{-5}$ and $b_{1}d=1.384\times10^{-2}$.
The shaded region is the part of Minkowski spacetime covered by this chart.
The figure shows the branch $t+b_1/(2b_2)>|z|$ ($\tilde U,\tilde V<0$). The opposite branch $t+b_1/(2b_2)<-|z|$ ($\tilde U,\tilde V>0$) covers the mirror region above.
The black dashed lines are the null lines $\tilde{U}=0$ and $\tilde{V}=0$.
Each passes through the Minkowski origin $(\tilde{U},\tilde{V})=(0,0)$, the image of $t\to\infty$ at fixed $z$, and continues to future null infinity.
Solid blue curves are constant-$\tau$ hyperboloidal slices with $R=20d$, $W=80d$, and $m=4$.
Dashed blue curves are the constant-$t$ slices at the same three times.
From $\mathcal{I}^{-}$ toward the origin, both families are $t/d=\tau/d=5\times10^{3}$, $10^{4}$, and $10^{5}$.
Each hyperboloidal slice meets the Milne/Rindler horizons $\tilde{U}=0$ at the left compactified end and $\tilde{V}=0$ at the right compactified end.
Dashed red curves are $z=\mathrm{const.}$ at $z/d=0$, $\pm5\times10^{3}$, and $\pm5\times10^{4}$.
The lower edges of the shaded region are $\mathcal{I}^{-}_{\rm L}$ and $\mathcal{I}^{-}_{\rm R}$, where $\mathrm{e}^{-A}=0$.
}
\label{fig:penrose-constpot}
\end{figure}

In Ref.~\cite{He:2026mvn}, no spacetime singularity was found after the collisions, but the approximate asymptotic boundary conditions leave the late-time geometry difficult to access.
The hyperboloidal approach now lets us investigate it.

For $n$-bounce collisions, we find that the kink and antikink leave through the outflow boundary $\mathcal{H}_{\mathrm{P}}$ in finite hyperboloidal time $\tau$.
The scalar then relaxes to the $\phi=+1$ vacuum after the pair separates.
Figure~\ref{fig:ricci} shows the spatial profile of the Ricci scalar $\mathcal{R}$ at $\tau=5000d$, {after the kink and antikink exit}, where the curvature profile remains below $4.4\times 10^{-6}\,d^{-2}$ on the whole spatial domain.
For the escaping collisions studied here, we compare the late-time metric with the flat vacuum solution of
Eqs.~\eqref{eq:Atteq}--\eqref{eq:H}
\begin{equation}
\mathrm{e}^{-A(t,z)}=b_{2}(t^{2}-z^{2})+b_{1}t+b_{0},\quad \phi\equiv1
\label{eq:constpot}
\end{equation}
with vanishing Ricci scalar $\mathcal{R}=2(b_{1}^{2}-4b_{2}b_{0})\equiv0$ (see Fig.~\ref{fig:constpot}).
For such a solution, the conformally flat coordinate chart $(t,z)$ only covers a portion of Minkowski spacetime.
Defining two null coordinates 
\begin{align}
\tilde{U}&=-\frac{1}{b_2(t-z)+b_1/2},
\\
\tilde{V}&=-\frac{1}{b_2(t+z)+b_1/2},
\end{align}
the metric becomes $\mathrm{d}s^2=-{\mathrm{d}\tilde{U}\mathrm{d}\tilde{V}}$, which is completely regular and extendible at the Minkowski origin $(\tilde{U},\tilde{V}) = (0,0)$ (the image of $t\to\infty$ at fixed $z$); see Fig.~\ref{fig:penrose-constpot}.
The metric of this exact flat solution extends through the wedge tip, while its dilaton $\varphi=2\ln|b_2\tilde U\tilde V|$ diverges there.

For a central observer at $(\tau,z=0)$, both the proper time to the Minkowski origin and the proper distance along the hyperboloidal slice to the compactified boundaries are finite:
\begin{align}
\Delta \tau_p^o&=\int_\tau^{\infty} \mathrm{e}^{A(t,0)}\,\mathrm{d}t=\dfrac{1}{b_{2}\tau+b_{1}/2},
\\
\Delta\ell&=\int_{0}^{R}\mathrm{e}^{A(\tau,\rho)}\,\mathrm{d}\rho
+\int_{R}^{S}\mathrm{e}^{A(\tau-\rho+x,\,x)}\sqrt{\frac{2-G}{G}}\,\mathrm{d}\rho,
\label{eq:properell}
\end{align}
where $x=x(\rho)$ is the inverse of Eq.~\eqref{eq:compact}.
The proper distance $\Delta\ell$ does not have a compact formula for the analytical solution~\eqref{eq:constpot}, so we compute it numerically on the $\tau/d=5000$ slice for the $n$-bounce collisions in Fig.~\ref{fig:ricci}.

For long-lived bions, the late-time geometry differs qualitatively because the scalar field does not settle into a Minkowski or AdS$_2$ vacuum of Eq.~\eqref{eq:Vpot} (see Table~\ref{tab:ricci-bion}).
The lapse still decays as $\mathrm{e}^{A}\sim t^{-2}$, suppressing the coordinate source $\mathrm{e}^{2A}V_{,\phi}$ in Eq.~\eqref{eq:phitteq}.
The collapse of $\mathrm{e}^{A}$ makes the proper distance $\Delta\ell$ [Eq.~\eqref{eq:properell}] shrink by a large amount (see Table~\ref{tab:ricci-bion}).
On the late slice $\tau=10^{5}d$, the matter field $\phi$ and the Ricci scalar $\mathcal R=\kappa V(\phi)$ are nearly uniform across the bulk (Fig.~\ref{fig:ricci-bion}).
Because $\mathcal{R}$ is nearly constant in the bulk, we can still approximate the late-time bion metric in the bulk using the metric form of the constant-potential family~\eqref{eq:constpot} with nonzero constant curvature $2(b_{1}^{2}-4b_{2}b_{0})=\langle\mathcal{R}(\tau,0)\rangle$ (see Fig.~\ref{fig:constpot-bion} for $v=0.257$).
As $\Delta\ell$ shrinks, the scalar field at $\rho=S$ undergoes $\mathcal{O}(1)$ excursions from its $\mathrm{AdS}_2$ vacuum value $\phi=-1$.}
The surface $\rho=S$ remains a future null outflow boundary whose Ricci scalar $\mathcal{R}_{\mathcal H}=\kappa V(\phi_{\mathcal H})$ oscillates, repeatedly rising above the vacuum value $-2\kappa^2/(9d^2)$ (see Fig.~\ref{fig:ricci-horizon}).

\begin{figure}[t]
\centering
\includegraphics[width=\columnwidth]{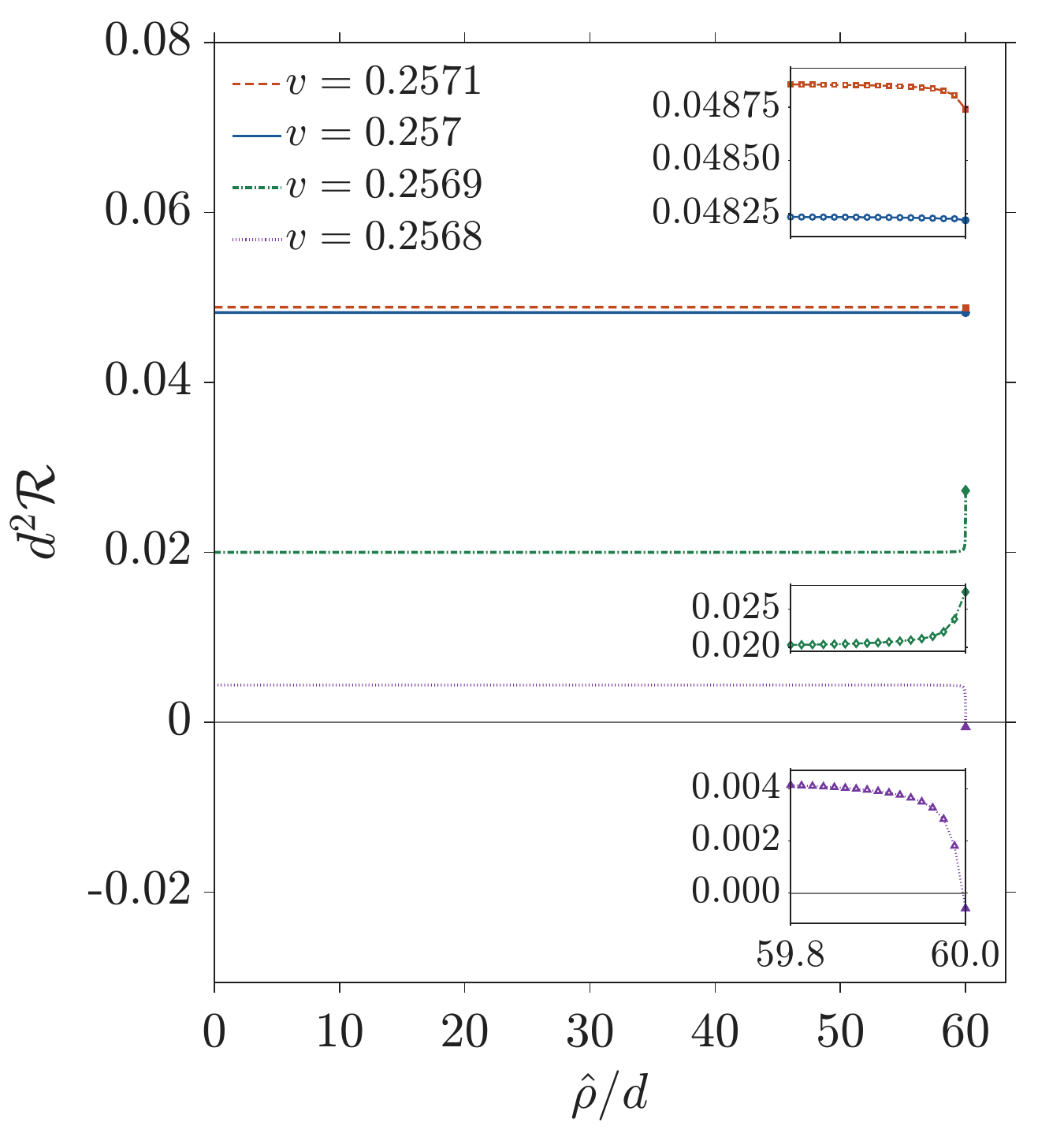}
\caption{Ricci scalar $\mathcal{R}$ on the half-domain slice $\hat{\rho}\ge0$ at $\tau=10^5d$ for long-lived bions with $v=0.2568$, $0.2569$, $0.257$, and $0.2571$.
Parameters are $\kappa=0.1$, $R=20d$, and $W=40d$.
The insets magnify $\hat{\rho}/d\in[59.8,60]$ so that the grid-point values near the boundary are visible.
The $v=0.257$ and $v=0.2571$ profiles overlap in the main panel.
}
\label{fig:ricci-bion}
\end{figure}

\begin{figure}[t]
\centering
\includegraphics[width=\columnwidth]{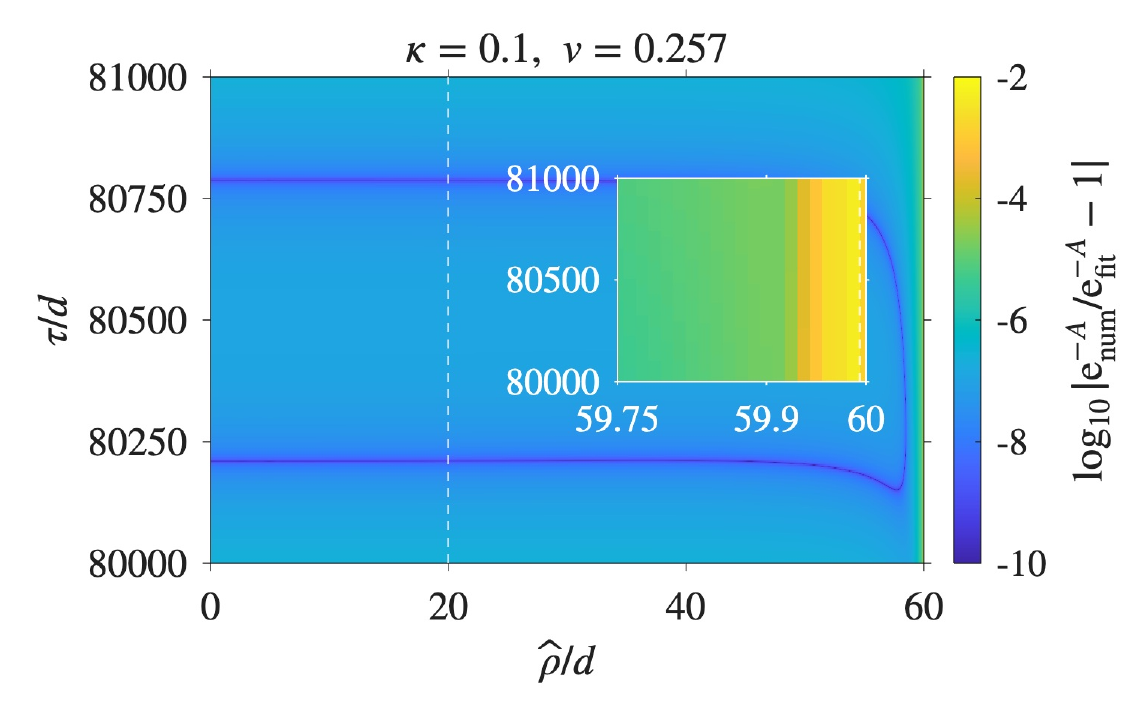}
\caption{
Logarithmic relative deviation $\log_{10}\bigl|\mathrm{e}^{-A}_{\mathrm{num}}/\mathrm{e}^{-A}_{\mathrm{fit}}-1\bigr|$ for the bion with $\kappa=0.1$ and $v=0.257$ on $\tau/d\in[80000,81000]$.
We fit the coefficients of $\mathrm{e}^{-A}$ in Eq.~\eqref{eq:constpot} to the origin history over the same interval, subject to $2(b_1^2-4b_2b_0)=\langle\mathcal{R}(\tau,0)\rangle$.
The brackets denote the time average over that interval, for which $d^2\langle\mathcal{R}(\tau,0)\rangle\simeq0.04828$.
The main panel shows the center and the layer, separated by the dashed line at $\hat\rho=R$.
The inset magnifies the region near the boundary $S=R+W$, where the relative deviations are much larger than those in the bulk.
The same procedure for $v=0.2568$, $0.2569$, and $0.2571$ gives comparable residuals.
}
\label{fig:constpot-bion}
\end{figure}

\begin{figure}
\centering
\includegraphics[width=\columnwidth]{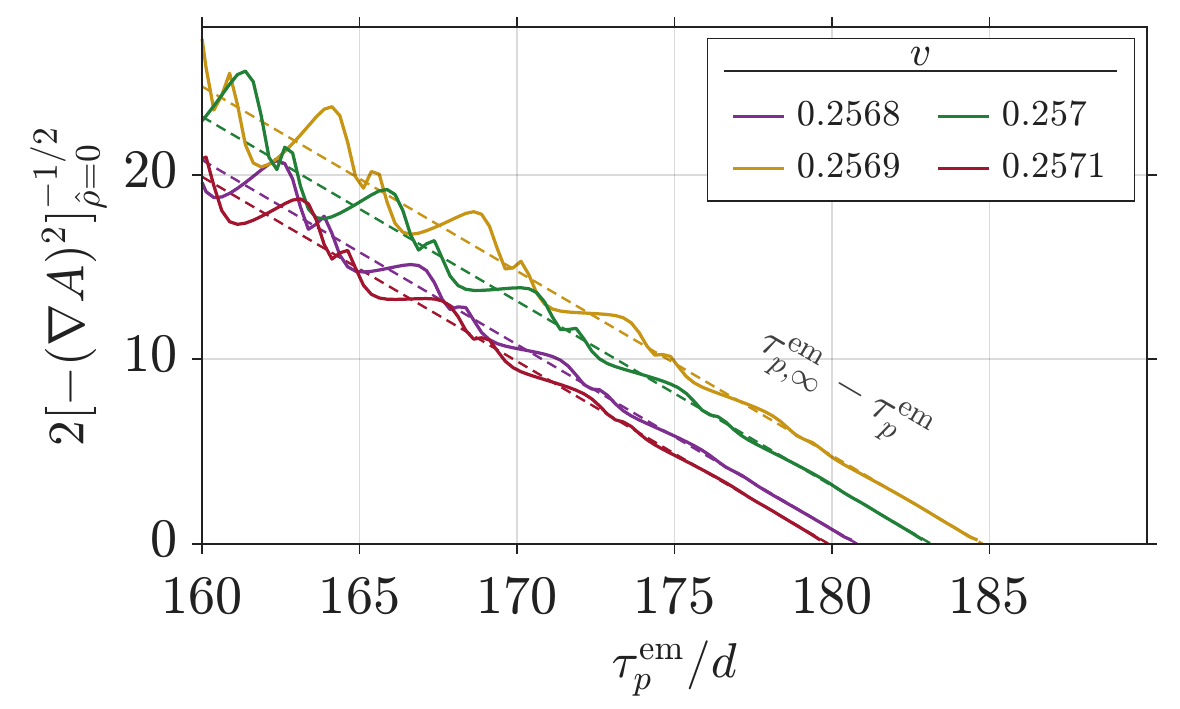}
\caption{ Estimates of $\tau_{p,\infty}^{\mathrm{em}}$ for the four bions at $\kappa=0.1$.
Dashed lines are $\tau_{p,\infty}^{\mathrm{em}}-\tau_p^{\mathrm{em}}$.
They reach zero at $\tau_{p,\infty}^{\mathrm{em}}/d=180.798$, $184.781$, $183.146$, and $179.888$ for $v=0.2568$, $0.2569$, $0.257$, and $0.2571$.
{The same relation~\eqref{eq:origin-lapse} holds for bions with $v=0.208$ and $0.252$ at $\kappa=0.1$ and bions at $\kappa=0.3$ and $\kappa=0.5$ as well, which are not shown here.}}
\label{fig:bion-sinf}
\end{figure}

If the observed late-time scaling $\mathrm{e}^{A(t,0)}\sim t^{-2}$ persists, the central timelike geodesic is future incomplete in the conformally flat chart.
Note that $(\nabla A)^{2} = \mathrm{e}^{-2A}[-(\partial_{t}A)^{2}+(\partial_{z}A)^{2}]$ and $\partial_z A=0$ at the center by symmetry. If the central lapse $\mathrm{e}^{A(t,0)}$ satisfies $\mathrm{d}A(t,0)/\mathrm{d}\ln t\to-2$, then
\begin{equation}
\left. \frac{2}{\sqrt{-(\nabla A)^2}} \right|_{\hat\rho=0}
= \bigl(\tau_{p,\infty}^{\mathrm{em}}-\tau_p^{\mathrm{em}}\bigr)\bigl[1+o(1)\bigr],
\label{eq:origin-lapse}
\end{equation}
where $\tau_{p,\infty}^{\mathrm{em}}\coloneqq\lim_{\tau_{\mathrm{em}}\to\infty}\tau_p^{\mathrm{em}}$ is the finite limiting proper time at the origin.
We use this relation to estimate $\tau_{p,\infty}^{\mathrm{em}}$, as shown in Fig.~\ref{fig:bion-sinf}.
The values of $\Delta \tau_p^o=\tau_{p,\infty}^{\mathrm{em}}-\tau_p^{\mathrm{em}}$ are listed in Table~\ref{tab:ricci-bion}.
Given that the Ricci scalar stays bounded throughout the resolved evolution, whether the metric admits a $C^2$ extension through the future endpoint of the central geodesic remains open.

\begin{table}[t]
\caption{Central scalar $\phi(\hat{\rho}=0)$, proper distance $\Delta\ell$, and remaining central proper time $\Delta \tau_p^o$ for the bions in Fig.~\ref{fig:ricci-bion}.
The central field $\phi(\hat{\rho}=0)$ is nearly constant through the bulk at $\tau=10^{5}d$.
From $\tau=0$ to $\tau=10^{5}d$, $\Delta\ell$ falls by five orders of magnitude.
The remaining proper time $\Delta \tau_p^o$ is evaluated at $\tau=10^{5}d$.
The last column is the largest dimensionless balance residual $d|B_{\mathcal{H}}|$ over the whole evolution.}
\label{tab:ricci-bion}
\centering
{\setlength{\tabcolsep}{1.2pt}\footnotesize\begin{tabular}{@{}cccccc@{}}
\toprule
$v$ & $\phi(\hat{\rho}=0)$ & \multicolumn{2}{c}{$\Delta\ell/d$} & $\Delta \tau_p^o/d$ & $\max d|B_{\mathcal{H}}|$ \\
\cmidrule(lr){2-2}\cmidrule(lr){3-4}\cmidrule(lr){5-5}\cmidrule(lr){6-6}
 & $\tau=10^{5}d$ & $\tau=0$ & $\tau=10^{5}d$ & $\tau=10^{5}d$ & $\tau\le10^{5}d$ \\
\midrule
$0.2568$ & $-0.80007$ & $47.387$ & $3.655\times10^{-4}$ & $0.142$ & $2.015\times10^{-3}$ \\
$0.2569$ & $-0.58347$ & $47.385$ & $4.060\times10^{-4}$ & $0.158$ & $1.811\times10^{-3}$ \\
$0.257$  & $0.11816$  & $47.384$ & $3.886\times10^{-4}$ & $0.151$ & $1.899\times10^{-3}$ \\
$0.2571$ & $0.08459$  & $47.383$ & $3.606\times10^{-4}$ & $0.140$ & $2.046\times10^{-3}$ \\
\bottomrule
\end{tabular}}
\end{table}

\begin{figure}[t]
\centering
\includegraphics[width=\columnwidth]{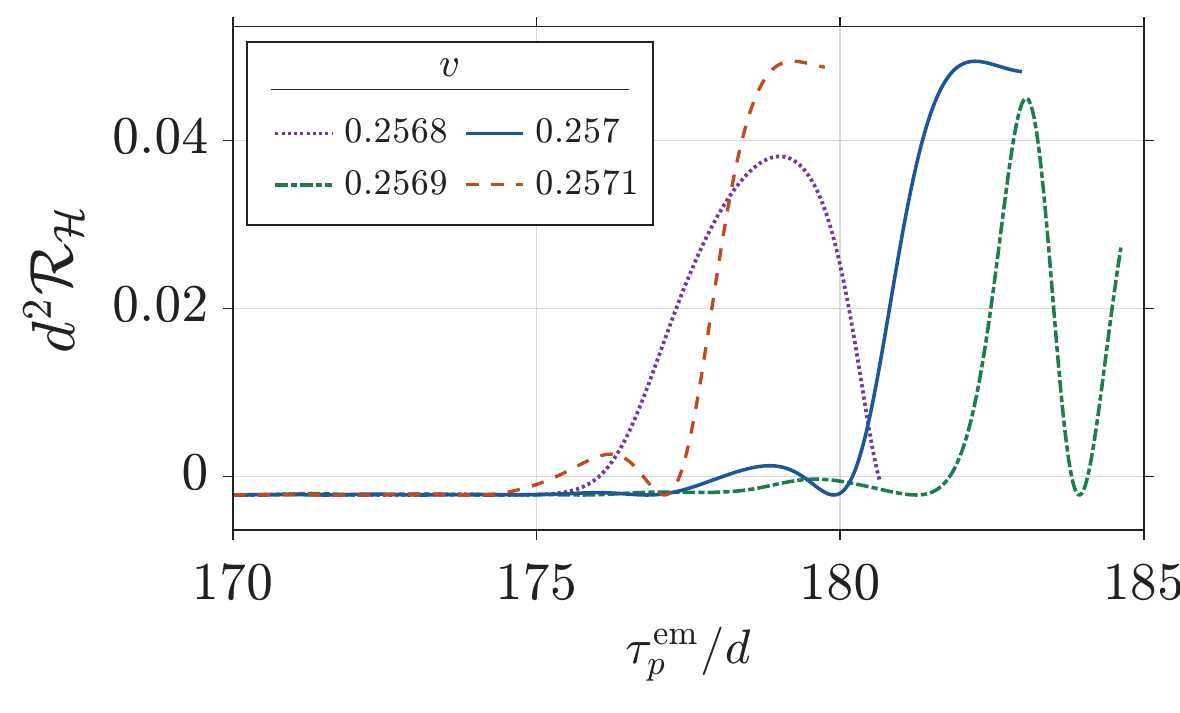}
\caption{Horizon Ricci scalar $\mathcal{R}_{\mathcal{H}}$ versus emission time $\tau_p^{\mathrm{em}}$ for the four bions of Fig.~\ref{fig:ricci-bion}.
Note that $\mathcal{R}_{\mathcal{H}}=\kappa V(\phi_{\mathcal{H}})$ and $\phi_{\mathcal{H}}=\chi_{\mathcal{H}}-1$, and the $\mathrm{AdS}_{2}$ floor is $d^{2}\mathcal{R}_{\mathcal{H}}=-2\kappa^{2}/9\simeq-0.00222$ with $\kappa=0.1$.}
\label{fig:ricci-horizon}
\end{figure}

\section{Conclusion}
\label{sec:conclusion}

In this work, we have developed a scri-fixing hyperboloidal framework for studying linear perturbations and fully nonlinear kink-antikink collisions in $(1+1)$-dimensional MMSS dilaton gravity, enabling stable, long-time evolutions.
On the hyperboloidal layers, we bring $\mathrm{AdS}_2$ Poincar\'e horizons onto the computational grid at fixed coordinate locations without artificial outer-boundary reflections.
For nonlinear collisions, subtracting the asymptotic $\mathrm{AdS}_2$ vacuum regularizes the conformal factor and source terms at the compactified boundaries.

We validated the framework in the linear regime through an exact energy--flux balance law and direct waveform extraction at the Poincar\'e horizon.
The extracted ringdown frequencies agree with independent frequency-domain exterior complex scaling calculations of the least-damped QBSs; for $\kappa=0.3$ and $0.5$, the ringing is followed at late times by oscillating power-law tails $\sim u^{-3/2}\sin(\mu u)$.

In the fully nonlinear regime, we evolved symmetric kink-antikink collisions on the half domain using fourth-order finite differences with characteristic interface matching.
The constraint violations remain small throughout the evolution and exhibit fourth-order convergence away from the collision instants, while a nonlinear energy--flux balance law is satisfied at the Poincar\'e horizon.
On the emitter's proper clock, resonant peaks near the longest-lived QBS frequency $\omega_R$ provide direct numerical evidence of QBS leakage.
The 1-bounce and 2-bounce spectra also show peaks near $2\omega_R$, and the bion spectra contain additional peaks that vary with the initial velocity.

The Ricci scalar remains finite in all simulated collisions.
The late-time decay of the central conformal factor, $\mathrm{e}^{A(t,0)}\sim t^{-2}$, suggests that the central worldline spans a finite interval of proper time in the conformally flat chart.
For the escaping collisions studied here, the matter field relaxes to the Minkowski vacuum after the pair separates, and the late-time metric is well approximated by a flat wedge.
For long-lived bions, the matter field and the Ricci scalar $\mathcal R=\kappa V(\phi)$ are nearly uniform across the bulk on late slices.

The hyperboloidal framework provides a clean, accurate tool for quantifying asymptotic radiation and late-time geometry in self-gravitating soliton dynamics.
It also opens the door to applying hyperboloidal compactification to other nonlinear dilaton-gravity and higher-dimensional soliton systems, provided that outgoing radiation can propagate to a null asymptotic boundary.

\begin{acknowledgments}
Z.-T. H. thanks Yu Tian for helpful discussions.
Y. Z. is supported by the National Natural Science Foundation of China (Grant Nos.\ 12675076 and 12175169).
A. Z. is supported by NSF Grant No. 2309084 to the University of Maryland.

\end{acknowledgments}

\appendix
\section{Exterior complex scaling method for solving QNMs and QBSs}
\label{app:ecs}

{In this appendix, we study the spectrum of linear perturbations about the static kink background.}
Substituting $\psi=\mathrm e^{-i\omega t}\hat\psi(z)$ into Eq.~\eqref{eq:linmaster} gives a Schr\"odinger-like equation
\begin{equation}
{\hat\psi_{,zz}+(\omega^2-V_{\rm eff})\hat\psi=0.}
\label{eq:ecs-frequency-master}
\end{equation}
{At the Poincar\'e horizon $z\to-\infty$, we impose a purely outgoing boundary condition, $\hat\psi\sim\mathrm e^{-i\omega z}$.}
{At Minkowski infinity $z\to\infty$, the two asymptotic branches have the form }
\begin{equation}
{\hat\psi}\sim\mathrm e^{iqz},\quad q^2=\omega^2-\mu^2.
\label{eq:ecs-dispersion}
\end{equation}
We consider QBSs, which decay spatially at the Minkowski end, and QNMs, which satisfy the purely outgoing condition there.
For damped modes $\mathrm{Im}\omega<0$, these two boundary conditions select opposite branches of $q$.
However, a hypothetical unstable QNM ($\mathrm{Im}\omega>0$) would decay spatially at the Minkowski end.
Fortunately, the linear stability of our model has been proved in Ref.~\cite{Zhong:2021gxs}.
Since $V_{\rm eff}$ is real, modes with frequencies $\omega$ and $-\omega^*$ are related by complex conjugation, so we restrict attention to oscillatory modes with $\mathrm{Re}\omega>0$.
{Using Eq.~\eqref{eq:ecs-dispersion}, the outgoing QNM branch for damped modes is characterized by $\mathrm{Re} q>0$ and $\mathrm{Im} q<0$, whereas the QBS branch corresponds to the opposite square root, with $\mathrm{Re} q<0$ and $\mathrm{Im} q>0$.}

{We compute QNMs and QBSs via the exterior complex scaling (ECS) method~\cite{Simon:1979ecs,Ogawa:2026ecs}, which converts the resonance problem into a non-Hermitian spectral problem.
{In the exterior regions, the effective potential and mode functions are analytically continued to complex contours chosen so that the selected asymptotic solutions decay.}}
To construct the complex contours, we use the original proper spatial coordinate $\xi$ in Eq.~\eqref{eq:xi}, in which the kink background is known analytically.
{Specifically, each contour consists of a real central interval that bypasses the complex singularities of $V_{\rm eff}(\xi)$, joined to two deformed exterior paths along which the selected asymptotic modes decay.}

First, the effective potential $V_{\rm eff}(\xi)$ reads 
\begin{equation}
V_{\rm eff}(\xi)=\frac{\mathrm e^{2A_{\rm K}}}{d^{2}}
\left[
\frac{\kappa}{12}(\eta^4-4\eta+3)
+\frac{2(5\eta^2+8\eta+5)}{(\eta+2)^2}
\right].
\label{eq:ecs-potential}
\end{equation}
Here $\eta=\tanh(\xi/d)$ and $\mathrm e^{2A_{\rm K}}=(1+\eta)^{\kappa/3}\mathrm e^{-\kappa\eta^2/12}$, with the power defined by continuation from the real $\xi$ axis.
The potential has two singularity families in the complex $\xi$ plane,
\begin{equation}
\begin{aligned}
\cosh(\xi/d)=0:\quad &\xi/d=i\pi\left(n+\tfrac12\right),\\
2+\tanh(\xi/d)=0:\quad &\xi/d=-\tfrac12\ln3+i\pi\left(n+\tfrac12\right),
\end{aligned}
\label{eq:ecs-singularities}
\end{equation}
where $n\in\mathbb Z$.
{To avoid these singularities, we keep a central interval $[\xi_1,\xi_2]$ of the contours on the real $\xi$ axis, with $\xi_1/d<-\tfrac12\ln3$ and $\xi_2>0$.}

{Second, to construct the two exterior paths, we relate the conformal coordinate $z$ to $\xi$ in the asymptotic regions.}
Using Eq.~\eqref{eq:Zdef} gives
\begin{equation}
\begin{aligned}
-z&
\sim r(\xi)\coloneqq\frac{\mathrm e^{-k\xi-A_{\rm M}}}{k},
&&\xi\to-\infty,\\
z&\sim\mathrm e^{-A_{\rm M}}\xi,
&&\xi\to+\infty.
\end{aligned}
\label{eq:ecs-asymptotic-distances}
\end{equation}
Thus, the AdS outgoing factor $\mathrm e^{-i\omega z}$ is asymptotically proportional to $\mathrm e^{i\omega r}$, whereas the Minkowski factor $\mathrm e^{iq z}$ is proportional to $\exp [ {iq\mathrm e^{-A_{\rm M}}\xi}]$.
{On the AdS side, because this outgoing phase is linear in $r$ rather than $\xi$, we choose a straight ray in the $r$ plane anchored at $r(\xi_1)$,}
\begin{equation}
r= r(\xi_1)+\mathrm e^{i\theta_{\rm A}}s,
\label{eq:ecs-r}
\end{equation}
with a contour parameter $s/d\ge0$ and a rotation angle $\theta_{\rm A}$, or equivalently, in the $\xi$ plane,
\begin{equation}
{\xi_{\rm L}(s)}=-\frac1k\ln\!\left(\mathrm e^{-k\xi_1}+k\mathrm e^{A_{\rm M}+i\theta_{\rm A}}s\right).
\label{eq:ecs-contour-left}
\end{equation}
On the Minkowski side, $z$ and $\xi$ are asymptotically proportional by a positive real factor, so we choose a straight ray in $\xi$ anchored at $\xi_2$,
\begin{equation}
\xi_{\rm R}(s)=\xi_2+\mathrm e^{i\theta_{\rm M}}s.
\label{eq:ecs-contours}
\end{equation}
For simplicity, we restrict the rotation angles to $0\le\theta_{\rm A},\theta_{\rm M}<\pi/2$.
The left and right contours then lie in $\mathrm{Re}\xi\le\xi_1$ and $\mathrm{Re}\xi\ge\xi_2$, respectively, and therefore avoid the singularities in Eq.~\eqref{eq:ecs-singularities}.

{Along the left contour $\xi_{\rm L}(s)$, the AdS outgoing factor has asymptotic $s$ dependence $\exp[i\omega\mathrm e^{i\theta_{\rm A}}s]$, whereas along the right ray $\xi_{\rm R}(s)$, the Minkowski factor has asymptotic $s$ dependence $\exp[iq\mathrm e^{-A_{\rm M}}\mathrm e^{i\theta_{\rm M}}s]$.
Their moduli contain the factors $\exp[-s\mathrm{Im}(\omega\mathrm e^{i\theta_{\rm A}})]$ and $\exp[-s\mathrm e^{-A_{\rm M}}\mathrm{Im}(q\mathrm e^{i\theta_{\rm M}})]$, respectively, so exponential decay as $s\to\infty$ requires
\begin{equation}
\mathrm{Im}\!\left(\omega\mathrm e^{i\theta_{\rm A}}\right)>0,
\qquad
\mathrm{Im}\!\left(q\mathrm e^{i\theta_{\rm M}}\right)>0.
\label{eq:ecs-decay}
\end{equation}
Writing $\omega=\omega_R-i\Gamma$ with $\omega_R,\Gamma>0$ for damped oscillatory modes, the first condition in Eq.~\eqref{eq:ecs-decay} reads $\omega_R\sin\theta_{\rm A}-\Gamma\cos\theta_{\rm A}>0$.
For the second condition, we write the outgoing root of Eq.~\eqref{eq:ecs-dispersion} as $q_{\rm out}=q_R-iq_I$ with $q_R,q_I>0$, so that $q_{\rm QBS}=-q_{\rm out}$ at the same $\omega$, which gives
\begin{equation}
\begin{aligned}
\text{QNM}:&\quad q_R\sin\theta_{\rm M}-q_I\cos\theta_{\rm M}>0,\\
\text{QBS}:&\quad q_I\cos\theta_{\rm M}-q_R\sin\theta_{\rm M}>0.
\end{aligned}
\label{eq:ecs-right-angles}
\end{equation}
Thus, fixing $(\theta_{\rm A},\theta_{\rm M})$ selects an admissible spectral region for each branch without knowing an eigenfrequency in advance.
Equivalently, for a given damped mode, decay within $0\le\theta_{\rm A},\theta_{\rm M}<\pi/2$ requires $\theta_{\rm A}>\theta_{\rm A,min}\coloneqq\arctan(\Gamma/\omega_R)$, together with $\theta_{\rm M}>\theta_c$ for a QNM and $\theta_{\rm M}<\theta_c$ for a QBS, where $\theta_c\coloneqq\arctan(q_I/q_R)$.}

\begin{table}[t]
\caption{{Low-lying QNM and QBS frequencies.
The ECS calculations use $(\xi_1,\xi_2)=(-2,3/2)d$, $(\theta_{\rm A},L_{\rm A}/d,\theta_{\rm M},L_{\rm M}/d)=(50^\circ,220,88^\circ,120)$ for QNMs, and the same $(\theta_{\rm A},L_{\rm A},L_{\rm M})$ with $\theta_{\rm M}=0$ for QBSs (cross-checked against $\theta_{\rm A}=55^\circ$ calculations and independent Jost checks).
We use $(N_{\rm ext},N_{\rm C})=(385,81)$ Chebyshev modes in each exterior domain and in the central interval, respectively, with spectral convergence verified on every domain.}}
\label{tab:ecs-frequencies}
\centering
{\begin{tabular}{cccc}
\toprule
$\kappa$ & $n$ & $\omega_{\rm QNM}d$ & $\omega_{\rm QBS}d$\\
\midrule
$0.1$ & $0$ & $1.76220394-0.17191245i$ & $1.70582764-0.00070494i$ \\
 & $1$ & $1.67725973-0.30118714i$ & $1.82317670-0.29145397i$ \\
 & $2$ & $1.60324184-0.40451617i$ & $1.71619986-0.45036906i$ \\
 & $3$ & $1.53505088-0.49192229i$ & $1.63349329-0.56571269i$ \\
 & $4$ & $1.47020569-0.56829359i$ & $1.55783463-0.65532292i$ \\
 & $5$ & $1.40778442-0.63658740i$ & $1.48351233-0.73140034i$ \\
 & $6$ & $1.34719778-0.69858784i$ & $1.41166368-0.79873779i$ \\
\midrule
$0.3$ & $0$ & $1.54207527-0.29723157i$ & $1.63665751-0.03437338i$ \\
 & $1$ & $1.36016762-0.53235255i$ & $1.50210155-0.66407782i$ \\
 & $2$ & $1.21089619-0.70568042i$ & $1.28242365-0.94193281i$ \\
\midrule
$0.5$ & $0$ & $1.39628887-0.36159438i$ & $1.57792152-0.09417938i$ \\
 & $1$ & $1.15038233-0.68103563i$ & $1.19062369-0.92316251i$ \\
\bottomrule
\end{tabular}}
\end{table}

\begin{figure}[t]
\centering
\includegraphics[width=\columnwidth]{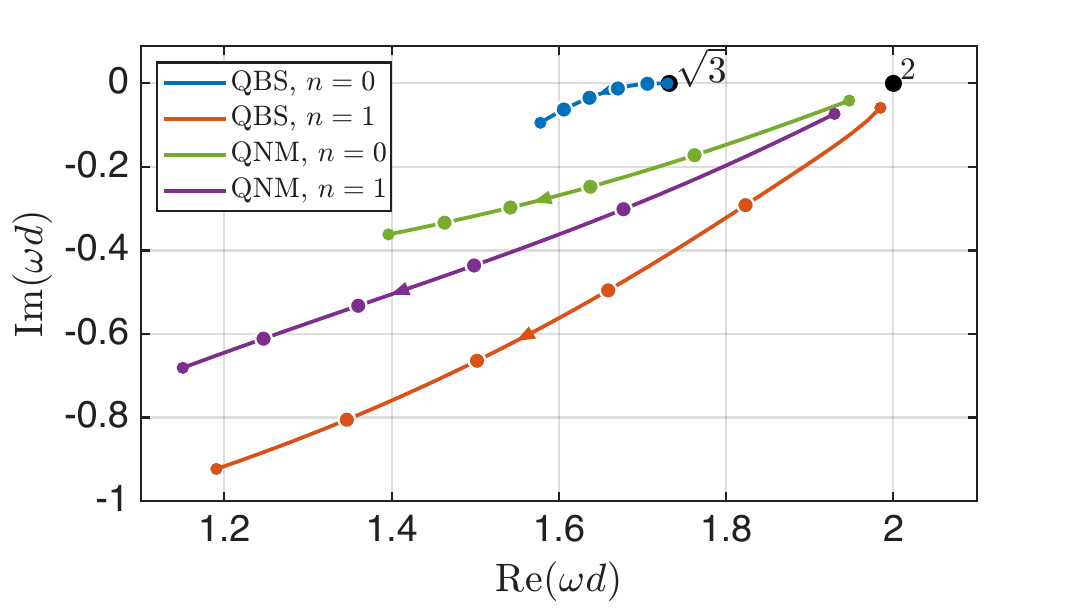}
\caption{Trajectories of the $n=0,1$ QBSs and QNMs in the complex $\omega d$ plane with $\kappa$ ranging from $0.01$ to $0.5$.
Colored filled circles mark $\kappa=0.01$, $0.1$, $0.2$, $0.3$, $0.4$, and $0.5$; the two black circles on the real axis mark the flat-space $\phi^4$ shape-mode frequency $\sqrt{3}$ and mass threshold $2$.
Arrows indicate increasing $\kappa$.
The $n=0$ QBS damping rates at $\kappa=0.01$ and $0.02$ are not resolved in our double-precision calculations and are displayed on the real axis.}
\label{fig:ecs-kappa-tracks}
\end{figure}

\begin{figure*}[t]
\centering
\includegraphics[width=\textwidth]{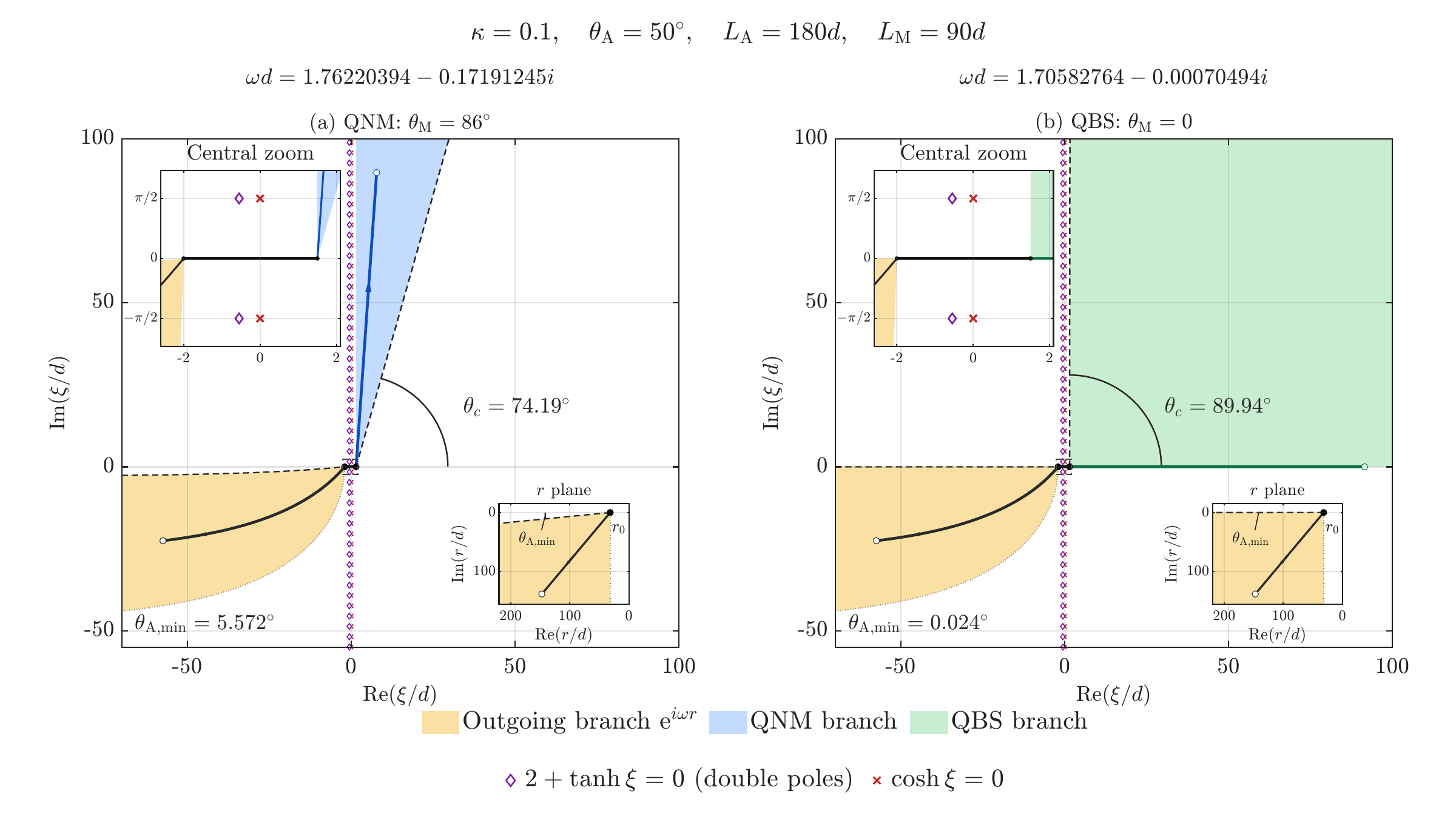}
\caption{{ECS contours and asymptotic decay regions in the complex $\xi$ plane for (a) the $n=0$ QNM ($\theta_{\rm M}=86^\circ$) and (b) the $n=0$ QBS ($\theta_{\rm M}=0$) at $\kappa=0.1$ from Table~\ref{tab:ecs-frequencies}, with $(\xi_1,\xi_2)=(-2,3/2)d$, $\theta_{\rm A}=50^\circ$, $L_{\rm A}=180d$, and $L_{\rm M}=90d$.
Solid curves (black on the central and AdS segments, colored on the Minkowski rays) trace the central interval and exterior paths (filled circles: interfaces $\xi_{1,2}$; open circles: truncated endpoints; arrows: increasing $s$).
Shaded regions mark where the corresponding asymptotic solutions satisfy Eq.~\eqref{eq:ecs-decay} within $0\le\theta_{\rm A},\theta_{\rm M}<90^\circ$, bounded by the critical rays $\theta_{\rm A,min}$ and $\theta_c$ (dashed) and the angular cutoff $\theta_{\rm A}=90^\circ$ (dotted).
Upper-left insets zoom in on the central interval and the singularities of Eq.~\eqref{eq:ecs-singularities}; lower-right insets show the AdS ray~\eqref{eq:ecs-r} in the $r$ plane with $r_0\coloneqq r(\xi_1)$ and reversed axes.}}
\label{fig:ecs-contours}
\end{figure*}

On each domain of the complex contour, let a prime denote differentiation with respect to its real parameter $s$, with $s=\xi$ in the center, and define $C_s=\mathrm e^{A_{\rm K}}/\xi'$.
Equation~\eqref{eq:Zdef} then gives $\partial_z=C_s\partial_s$, so Eq.~\eqref{eq:ecs-frequency-master} becomes
\begin{equation}
\left[-C_s^2\partial_s^2-C_s C_s'\partial_s+V_{\rm eff}(\xi(s))\right]\hat\psi
=\omega^2\hat\psi.
\label{eq:ecs-operator}
\end{equation}
We use a multi-domain Chebyshev pseudo-spectral method to solve this equation, truncating the left and right exterior contours to finite intervals $s\in[0,L_{\rm A}]$ and $s\in[0,L_{\rm M}]$, respectively.
Let $\hat\psi_{\rm L}(s)$, $\hat\psi_{\rm C}(\xi)$, and $\hat\psi_{\rm R}(s)$ denote the mode functions on $s\in[0,L_{\rm A}]$, $\xi\in[\xi_1,\xi_2]$, and $s\in[0,L_{\rm M}]$, respectively.
At the two outer endpoints, where the desired asymptotic branch has decayed, we impose homogeneous Dirichlet boundary conditions,
\begin{equation}
\hat\psi_{\rm L}(L_{\rm A})=
\hat\psi_{\rm R}(L_{\rm M})=0.
\label{eq:ecs-dirichlet}
\end{equation}
At the two interfaces $\xi=\xi_1$ and $\xi=\xi_2$, continuity of $\hat\psi$ and $\partial_z\hat\psi=C_s\partial_s\hat\psi$ requires
\begin{equation}
\begin{aligned}
\hat\psi_{\rm L}(0)&=\hat\psi_{\rm C}(\xi_1),\\
\hat\psi_{\rm L}'(0)&=\xi_{\rm L}'(0)\hat\psi_{\rm C}'(\xi_1)
=-\mathrm e^{A_{\rm M}+k\xi_1+i\theta_{\rm A}}\hat\psi_{\rm C}'(\xi_1),\\
\hat\psi_{\rm R}(0)&=\hat\psi_{\rm C}(\xi_2),\\
\hat\psi_{\rm R}'(0)&=\xi_{\rm R}'(0)\hat\psi_{\rm C}'(\xi_2)
=\mathrm e^{i\theta_{\rm M}}\hat\psi_{\rm C}'(\xi_2),
\end{aligned}
\label{eq:ecs-interface-matching}
\end{equation}
where we used the continuity of $\mathrm e^{A_{\rm K}}$ across each interface together with Eqs.~\eqref{eq:ecs-contour-left} and~\eqref{eq:ecs-contours}.
On the Chebyshev--Gauss--Lobatto grids of the three domains, assembling the block-diagonal Chebyshev discretization of the differential operator on the left-hand side of Eq.~\eqref{eq:ecs-operator} and replacing its six boundary and interface rows by Eqs.~\eqref{eq:ecs-dirichlet} and~\eqref{eq:ecs-interface-matching} defines the non-Hermitian operator matrix $\mathbf H_{\rm ECS}$.
This yields a linear generalized eigenvalue problem for $\lambda=\omega^2$,
\begin{equation}
\mathbf H_{\rm ECS}\mathbf u=\lambda\mathbf M\mathbf u,
\label{eq:ecs-pencil}
\end{equation}
where $\mathbf u$ collects the nodal values of $(\hat\psi_{\rm L},\hat\psi_{\rm C},\hat\psi_{\rm R})$, and $\mathbf M$ is the identity matrix with the same six boundary and matching rows set to zero.

From the finite eigenvalues $\lambda$ of Eq.~\eqref{eq:ecs-pencil}, we select modes $\omega=\sqrt{\lambda}$ satisfying the decay condition~\eqref{eq:ecs-decay} on the target Minkowski branch.
At the finite left endpoint $s=L_{\rm A}$, because $\mathrm{Im}[\omega r(\xi_1)]=-\Gamma r(\xi_1)<0$ offsets the asymptotic decay along the ray, we also require a sufficiently large net suppression exponent $\mathrm{Im}[\omega(r(\xi_1)+L_{\rm A}\mathrm e^{i\theta_{\rm A}})]$.
Because the finite-domain spectrum also contains discretized continuum and boundary-dependent modes, a small matrix residual alone does not identify a physical resonance.
In the infinite-domain limit, isolated resonance frequencies are independent of the contour parameters~\cite{Simon:1979ecs,Ogawa:2026ecs}.
We therefore vary the exterior lengths, rotation angles, and collocation orders to retain only invariant eigenvalues.
For these candidates, we further perform an independent Jost check~\cite{Glampedakis:2003jost}: starting from each candidate frequency, we shoot inward from the two ends to iteratively find the root where their Wronskian vanishes, and compare this converged root with the candidate itself.

{Table~\ref{tab:ecs-frequencies} lists the low-lying QNM and QBS frequencies obtained at $\kappa=0.1$, $0.3$, and $0.5$, indexed within each branch by $n=0,1,\dots$ in order of increasing $\Gamma$.
In particular, the least-damped ($n=0$) QBS at each $\kappa$ reproduces Table~\ref{tab:qbs}, whereas the $n=0$ QNM at $\kappa=0.1$ lies on the outgoing Minkowski branch even though $\mathrm{Re}\omega<\mu$.
{Figure~\ref{fig:ecs-kappa-tracks} shows how the frequencies of the two least-damped QBSs and QNMs vary with the gravitational coupling $\kappa$.
As $\kappa$ decreases, the least-damped QBS moves toward the $\phi^4$ shape-mode frequency $\omega d=\sqrt{3}$, while the $n=1$ QBS and both QNMs move toward the $\phi^4$ mass threshold $\omega d=2$.
}
The ECS contours and admissible decay regions for these two $n=0$ modes at $\kappa=0.1$ are illustrated {in} Fig.~\ref{fig:ecs-contours}: taking $\theta_{\rm M}=0<\theta_c$ keeps the right contour inside the QBS decay sector, whereas isolating the outgoing QNM requires rotating the Minkowski ray past $\theta_c\simeq 74.19^\circ$ (e.g., $\theta_{\rm M}=86^\circ$).}

\section{Nonlinear energy--flux balance from the null constraint}
\label{app:null-constraint-flux}

The nonlinear energy--flux balance law~\eqref{eq:nonlinE-flux} can also be obtained directly from the outgoing null constraint.
In this appendix, we use the retarded null coordinate $u=t-x=\tau-\rho$ and reserve $v=t+x$ for the advanced null coordinate.

The $uu$ component of the metric equation~\eqref{eq:metric} is
\begin{equation}
\mathcal{G}_{uu}=-2\nabla_{u}\nabla_{u}\varphi-(\partial_{u}\varphi)^{2}=\kappa\mathcal{T}_{uu},
\quad
\mathcal{T}_{uu}=(\partial_{u}\phi)^{2}.
\label{eq:Guu-anil}
\end{equation}
In the sector $\varphi=2A$, Eq.~\eqref{eq:Guu-anil} reduces to the outgoing null constraint
\begin{equation}
\mathscr{N}_{u} = \partial_{u}^{2}A-(\partial_{u}A)^{2}+\frac{\kappa}{4}(\partial_{u}\phi)^{2}=0.
\label{eq:null-constraint-A}
\end{equation}
To relate this constraint to the nonlinear energy--flux balance law~\eqref{eq:nonlinE-flux}, we rewrite it in terms of the vacuum-subtracted fields $a=A-A_0$ and $\chi=\phi+1$:
\begin{equation}
\partial_{u}^{2}a-(\partial_{u}a)^{2}-2(\partial_{u}A_{0})(\partial_{u}a)
+\frac{\kappa}{4}(\partial_{u}\chi)^{2}=0,
\label{eq:null-constraint-subtracted}
\end{equation}
where the identity $\partial_{u}^{2}A_{0}=(\partial_{u}A_{0})^{2}$ for the boosted reference field $A_0=-\ln(kD)$ is used.
At the Poincar\'e horizon ($v\to\infty$ with fixed finite $u$),
\begin{equation}
D=\frac{\alpha+\beta}{2}v+\frac{\beta-\alpha}{2}u+C \to \infty,
\end{equation}
so $\partial_{u}A_{0}=(\alpha-\beta)/(2D)\to 0$, and Eq.~\eqref{eq:null-constraint-subtracted} becomes
\begin{equation}
\mathscr{N}_{u,\mathcal{H}}=\partial_{u}^{2}a_{\mathcal{H}}-(\partial_{u}a_{\mathcal{H}})^{2}
+\frac{\kappa}{4}(\partial_{u}\chi_{\mathcal{H}})^{2}=0.
\label{eq:null-constraint-horizon}
\end{equation}
Using $w^{\Phi}_{\mathrm{out}}=2\partial_u \Phi$ for $\Phi=a,\chi$, Eqs.~\eqref{eq:Casimir-horizon} and~\eqref{eq:nonlinE-flux} give the horizon expressions
\begin{equation}
\begin{aligned}
E_{\mathcal H}
&=\frac{4(\alpha+\beta)}{\kappa}\,\mathrm{e}^{-a_{\mathcal H}}\partial_u a_{\mathcal H},
\\
\mathcal F_{\mathcal H}
&=(\alpha+\beta)\,\mathrm{e}^{-a_{\mathcal H}}(\partial_u\chi_{\mathcal H})^2.
\end{aligned}
\end{equation}
Since $u=\tau-S$ at the horizon, $\partial_\tau E_{\mathcal H}=\partial_u E_{\mathcal H}$.
Differentiating $E_{\mathcal H}$ and applying the horizon constraint~\eqref{eq:null-constraint-horizon} gives
\begin{equation}
\partial_\tau E_{\mathcal H}+\mathcal F_{\mathcal H}
=\dfrac{4(\alpha+\beta)}{\kappa}\,\mathrm{e}^{-a_{\mathcal H}}\mathscr{N}_{u,\mathcal{H}}
=0.
\label{eq:fluxlaw-null-constraint}
\end{equation}
Thus the local energy--flux balance law~\eqref{eq:nonlinE-flux} is equivalent to the outgoing null constraint at the Poincar\'e horizon.

\bibliography{refs}

\end{document}